\documentclass[pdflatex,sn-nature]{sn-jnl}

\usepackage[T1]{fontenc}
\usepackage[utf8]{inputenc}
\usepackage{graphicx}%
\usepackage{multirow}%
\usepackage{amsmath,amssymb,amsfonts}%
\usepackage{amsthm}%
\usepackage{mathrsfs}%
\usepackage[title]{appendix}%
\usepackage{xcolor}%
\usepackage{textcomp}%
\usepackage{manyfoot}%
\usepackage{booktabs}%
\usepackage{placeins}
\hypersetup{hidelinks,allcolors=black,hypertexnames=false}

\newcommand{\GTeh}{GT^{\mathrm{eh}}}
\newcommand{\dgm}[3]{$[\mathrm{#1}\,|\,\mathrm{#2}\,|\,\mathrm{#3}]$}

\theoremstyle{thmstyleone}%
\theoremstyle{thmstyletwo}%

\theoremstyle{thmstylethree}%

\begin{document}

\title{Stochastic Self-Energies for Thousands of Electrons: A Unified Framework from the Two-Particle Correlation Function}
\author*[1,2]{\fnm{Xuance} \sur{Jiang}}\email{xuance@ucsb.edu}

\author*[1,2]{\fnm{Vojt\v{e}ch} \sur{Vl\v{c}ek}}\email{vlcek@ucsb.edu}

\affil[1]{\orgdiv{Department of Chemistry and Biochemistry}, \orgname{University of California, Santa Barbara}, \orgaddress{\city{Santa Barbara}, \postcode{93106}, \state{California}, \country{USA}}}

\affil[2]{\orgdiv{Materials Department}, \orgname{University of California, Santa Barbara}, \orgaddress{\city{Santa Barbara}, \postcode{93106}, \state{California}, \country{USA}}}

\abstract{Self-energies beyond $GW$ that are built from the two-particle correlation function, such as the electron--hole T-matrix self-energy $GT^{\rm eh}$, capture exchange and electron--hole ladder effects, including electron--magnon scattering in magnets, but their four-point quantities have restricted them to small systems. We present a general stochastic real-time framework that never forms these four-point quantities. Real-time propagation computes only the action of the two-particle response on a random source, and a final contraction turns this action into a sample of the self-energy. The required sources are nonlocal and non-Hermitian, and each is decomposed into two Hermitian parts that are propagated with standard time-dependent Hartree, Fock, or Hartree--Fock equations. Their linear response solves the corresponding Bethe--Salpeter-type equation in the time domain. Separating the excitation, the kernel, and the final contraction yields a modular construction of $GW$, SOSEX, and $GT^{\rm eh}$ contributions. For Ar, two stochastic representations of the same single-bubble diagram agree, and molecular ionization energies reproduce the SOSEX-induced increase found in a deterministic $GW$+SOSEX reference. Spin-resolved $GT^{\rm eh}$ calculations for Ni with a constant-dielectric model interaction resolve the majority--minority asymmetry expected from electron--magnon scattering, and the wall time per source sample grows approximately linearly up to 8640 valence electrons. The framework thus brings self-energies beyond $GW$ to system sizes far beyond those of conventional four-point implementations.}
\maketitle

\section{Introduction}
\label{sec:introduction}

Charged electronic excitations, namely the energies required to add an electron to or remove an electron from a molecule or solid, are measured in photoemission and set the band gap, determine charge transport, and underlie optical and magnetic spectroscopies. Efficient first-principles methods now describe the ground-state electronic structure of large molecules and solids \cite{Goedecker1999,GoedeckerScuseria2003,Skylaris2005,VandeVondele2005,Zhou2006,Neese2009,Saad2010,Baer2013,NeuhauserEmbedded2014}. In contrast, accurate wave-function methods for excited states, such as configuration interaction \cite{SzaboOstlund1996,SherrillSchaefer1999} and coupled cluster \cite{Cizek1966,Paldus1972,BartlettMusial2007,Krylov2008}, scale at least as $N_e^6$ with the number of electrons $N_e$ \cite{GoedeckerScuseria2003,KalimanKrylov2017} and are therefore limited to small systems.

In this context, many-body perturbation theory (MBPT) offers a more affordable route \cite{FetterWalecka2003,MartinReiningCeperley2016} based on reduced quantities, namely the quasiparticle correlation functions or Green's functions. The central quantity is the self-energy $\Sigma$, an energy-dependent, nonlocal potential that contains the exchange and correlation effects experienced by an added electron or hole. Hedin's equations \cite{Hedin1965,Aryasetiawan1998,Onida2002,Golze2019} determine $\Sigma$ from the one-particle Green's function $G$ and the screened Coulomb interaction $W$. Their simplest approximate closure yields the $GW$ approximation, $\Sigma=iGW$, which has become the standard approach to quasiparticle energies and band structures \cite{Strinati1980,Strinati1982,HybertsenLouie1985,HybertsenLouie1986}. This approximation, however, neglects the vertex function $\Gamma$, a three-point object that corrects both the polarizability and the self-energy. Going beyond $GW$ thus amounts to including nonlocal vertex approximations, such as second-order screened exchange (SOSEX), which reduce self-screening and improve quasiparticle energies \cite{DelSole1994,Bruneval2005,Morris2007,Shishkin2007,Romaniello2009,Romaniello2012,StarkeKresse2012,MaggioKresse2017,Ren2015SOSEX,Gruneis2014}.

An alternative, equivalent form of Hedin's equations is better suited to the correlated motion of an electron and a hole. It expresses the self-energy through the two-particle correlation function, which depends on four space-time points \cite{Onida2002,Strinati1988,RohlfingLouie2000}. Together with the interaction, it forms a generalized four-point effective interaction $\mathcal{K}$, and the self-energy is $\Sigma = iG\mathcal{K}$ \cite{Romaniello2012,StarkeKresse2012,orlando2023three} ($\mathcal{K}$ is denoted $T$ in Ref.~\cite{orlando2023three}). Both forms are exact, but they lead to different approximations: treating $\mathcal{K}$ rather than $\Gamma$ captures the scattering of the quasiparticle with electron--hole pairs of either spin directly, and $GW$ and SOSEX reappear as particular choices of $\mathcal{K}$ \cite{Romaniello2012,orlando2023three}. Summing the repeated scattering of an electron and a hole, that is, the electron--hole ladder diagrams, gives the electron--hole T-matrix $T^{\rm eh}$ and the self-energy $GT^{\rm eh}$ \cite{orlando2023three,Muller2016}. The particle--particle ladders give the analogous $T^{\rm pp}$, which we do not consider here \cite{orlando2023three}. In magnetic materials, $GT^{\rm eh}$ describes the scattering of electrons by magnons (collective spin waves) and Stoner excitations (single-particle spin flips), which produces spin-dependent lifetimes, satellites, and band anomalies \cite{Muller2016,Zhukov2004,Zhukov2006,Muller2019,Mlynczak2019,Nabok2021}. This electron--hole self-energy $GT^{\rm eh}$ is the main target of the present work.

These extensions are computationally demanding. Conventional $GW$ implementations sum over many unoccupied states and scale as $N_e^3\text{--}N_e^4$ \cite{Golze2019,Pham2013}. Compression, massive parallelization, and reduced-scaling algorithms have extended their reach but not removed this bottleneck \cite{Deslippe2012,Nguyen2012,Liu2016}. Nonlocal vertex corrections scale as $N_e^6$ \cite{MaggioKresse2017}, and even second-order approximations as $N_e^5$ \cite{Ren2015SOSEX,Gruneis2009}. Despite tensor-hypercontraction factorizations, self-consistent vertex-corrected $GW$ has so far been limited to molecules and small periodic cells \cite{Pokhilko2024GWSOX,Pokhilko2024THCvertex}, and explicit storage of $T^{\rm eh}$ restricts conventional $GT^{\rm eh}$ implementations to small cells and orbital spaces \cite{Muller2019,Nabok2021}. Consequently, corrections beyond $GW$ are usually neglected, even in large systems such as interfaces, defects, and magnets.

Stochastic electronic-structure methods avoid this bottleneck by replacing sums over orbitals and contractions of large tensors with averages over a small number of random vectors. The cost is then set by the desired statistical error rather than by the size of the orbital space. In extended systems, random errors from different regions partly cancel (self-averaging), so the number of samples needed can even decrease as the system grows \cite{Baer2013,Vlcek2018}. This strategy has proved successful for density-functional theory \cite{Baer2013}, second-order M\o{}ller--Plesset and Green's-function theory \cite{Neuhauser2013MP2,Neuhauser2017GF2}, hybrid functionals \cite{Neuhauser2016StochasticRSH,Bradbury2023FragmentedExchange}, the Bethe--Salpeter equation \cite{Rabani2015,Bradbury2022}, and cluster expansions for correlation and excitation energies \cite{Canestraight2026SCE,Canestraight2026SCEexc}. For quasiparticles, stochastic formulations of $GW$, reaching systems beyond $10^4$ electrons \cite{Vlcek2018,Neuhauser2014,Vlcek2017}, its spin-resolved
extension \cite{jiang2026stochastic}, and of the $GW\Gamma$ vertex correction \cite{Vlcek2019,MejutoZaera2022} have been developed. A stochastic formulation of $\Sigma = iG\mathcal{K}$ for a general four-point $\mathcal{K}$, and in particular of $GT^{\rm eh}$, has not yet been built.

Here we present a unified stochastic Green's-function framework for electron--hole self-energies built from the two-particle correlation function. Its central idea is that no four-point quantity is ever constructed. Real-time propagation computes only the action of the two-particle response on a random source, and a final contraction turns this action into a self-energy. The random sources required for exchange and ladder diagrams are nonlocal and non-Hermitian, and we propagate each of them by splitting it into two Hermitian parts that standard time-dependent mean-field codes can treat. Every member of the resulting family is specified by three independent choices, namely the source vertex, which forms the perturbation that excites the system (the kick), the kernel, which is set by the induced terms updated during the propagation, and the closing vertex, which completes the diagram (the contraction). Because the choices are independent, one algorithm generates electron--hole diagrams of direct, exchange, ladder, and mixed type, including $GW$, SOSEX, and $GT^{\rm eh}$, and in principle the vertex-corrected $GW\Gamma_x$. A new approximation therefore needs no new implementation, although its analytic properties must still be checked. The cost per source sample grows approximately linearly with system size, and we evaluate spin-resolved $GT^{\rm eh}$ self-energies, which describe electron--magnon scattering, for Ni supercells with up to 8640 valence electrons, far beyond the small cells accessible to conventional four-point implementations. We validate the framework on two equivalent representations of the same diagram in Ar and on the SOSEX correction to molecular ionization energies, and demonstrate it on the spin-dependent response of bulk Ni.

\section{Theory}
\label{sec:theory}

In this work, we generalize the real-time construction of stochastic $GW$ from the two-point screened interaction to four-point correlators. In that method \cite{Vlcek2018,Neuhauser2014,Vlcek2017}, the screened interaction $W$ is never constructed. Instead, a random vector is combined with the target orbital into a local potential, and the system is perturbed by this potential. Time-dependent Hartree (TDH) propagation of a few stochastic occupied orbitals then yields the induced potential, which is the action of $W_c=W-v$ on the product of the random vector and the target orbital. Only occupied states are propagated, so no sum over unoccupied states is required.

Beyond stochastic $GW$ and its vertex-corrected extension \cite{Vlcek2019}, in which the perturbation, or source, is a local (Hartree) potential, the present formulation also allows nonlocal (Fock) sources that act on the spin-resolved density matrix. Such sources follow from the two-particle correlation function, which is the response of the one-particle Green's function to an arbitrary one-body perturbation, so the formalism places no restriction on the source. Real-time propagation is more restrictive, because a physical, unitary evolution can be driven only by a Hermitian perturbation. The local source of stochastic $GW$ satisfies this condition, but the exchange-type sources needed beyond $GW$ connect two different states, the target orbital and the one-particle line, and are therefore generally non-Hermitian. Their response nevertheless follows from two Hermitian propagations, so the unitary propagation of standard real-time codes can be used.

Once nonlocal sources are available, the source vertex, the kernel of the propagation, and the closing vertex can be chosen independently, and each combination defines a self-energy approximation. Because the formulation is spinful, exchange-type sources and contractions can connect opposite spins, which gives access to spin-flip scattering. Sections~\ref{sec:se_action}--\ref{sec:modularity} develop the construction deterministically, and Sec.~\ref{sec:sampling} introduces the stochastic sampling, which replaces the integral over the points of the one-particle line by an average over random vectors.

\subsection{Correlation self-energy from the two-particle correlation function}
\label{sec:se_action}

We start from the form of Hedin's equations that expresses the self-energy through the two-particle correlation function \cite{Onida2002,Strinati1988,RohlfingLouie2000,orlando2023three}. On the time contour, this correlation function is the response of the one-particle Green's function $G$ to a nonlocal one-body perturbation $U$, $\mathcal L(12;1'2')=\delta G(1,1')/\delta U(2',2)$. It obeys a Bethe--Salpeter equation whose kernel $\Xi(12;1'2')=\delta\Sigma(1,1')/\delta G(2',2)$ is the derivative of the full self-energy $\Sigma$, including its Hartree, exchange, and correlation parts. In this form, the exact correlation self-energy can be expressed through a four-point effective interaction $\mathcal K$ \cite{Romaniello2012,StarkeKresse2012}, denoted $T$ in Ref.~\cite{orlando2023three} (Appendix~\ref{sec:contour_conventions}),
\begin{equation}
\begin{aligned}
\Sigma_c(12)&=iG(34)\,\mathcal K(13;24),\\
\mathcal K(13;24)&=\Xi(15;36)\,
\mathcal L(67;57^+)\,v(7,4)\,\delta(2,4).
\end{aligned}
\label{eq:rev3}
\end{equation}
Here $x=(\mathbf r,\sigma)$ combines position and spin, $1=(x_1,t_1)$ denotes a space-spin-time coordinate, and $1^+$ carries the time $t_1+0^+$. The bare interaction $v(1,2)=v(\mathbf r_1,\mathbf r_2)\,\delta(t_1-t_2)$ is instantaneous and independent of spin. Repeated internal coordinates are integrated, including the spin sum, and atomic units are used throughout.

Read from right to left, the second line of Eq.~\eqref{eq:rev3} follows the order of the algorithm developed below. At the source vertex, the bare interaction $v(7,4)$ couples the one-particle line $G(3,4)$ to an electron--hole pair. The pair then propagates according to $\mathcal L$, whose Bethe--Salpeter kernel is $\Xi$, and at the closing vertex the explicit $\Xi$ of Eq.~\eqref{eq:rev3} returns the induced response to the particle. We seek the general element $\Sigma_c(x,x')$ in position space. For this element, the target point and the one-particle line enter $\mathcal K$ only through their product with $v$, which forms a one-body source. The four-point interaction $\mathcal K$ is therefore needed only through the response of the system to this source, followed by the contraction at the closing vertex.

We evaluate Eq.~\eqref{eq:rev3} in a one-shot scheme, as in $G_0W_0$. The Green's function $G$ is replaced by the Green's function $G_0$ of a stationary reference Hamiltonian $H_0$ obtained from DFT or Hartree--Fock theory, both on the one-particle line and in the independent-particle part of $\mathcal L$. The remaining approximations concern the kernel that governs the response and the type of the source vertex and of the closing vertex.

\subsection{Equal-time reduction and real-time propagation}
\label{sec:lr_prop}

To evaluate the response in Eq.~\eqref{eq:rev3} by propagation, we first consider its time structure. In the one-shot scheme of Sec.~\ref{sec:se_action}, the reference self-energy is static, which makes an instantaneous kernel the natural choice. We therefore approximate $\Xi$ by the instantaneous kernel of a Hartree, Fock, or Hartree--Fock self-energy, built from $v$ or from a statically screened interaction. This applies both to the kernel of $\mathcal L$ and to the explicit $\Xi$ at the closing vertex, and the two need not be chosen alike. Each term of this kernel contains a single time, so the two members of every electron--hole pair in $\mathcal L$ share one time, and the Bethe--Salpeter equation closes on functions of two times (Appendix~\ref{sec:contour_conventions}). This is the common approach for two-particle response functions \cite{Onida2002,Strinati1988,RohlfingLouie2000}. The response remains frequency dependent, while the kernel is restricted to the selected instantaneous Hartree and exchange terms.

With an instantaneous kernel at one end of Eq.~\eqref{eq:rev3} and the instantaneous interaction $v$ at the other, only the equal-time component of $\mathcal L$, in which each pair shares one time, enters $\mathcal K$. It is the response of the one-body density matrix $\rho(x,x';t)=-iG(xt,x't^+)$ to the perturbation $U$. Its retarded part, $L^R(x_1x_1',t;\,x_2x_2',t')=-i\mathcal L^R(x_1t,x_2t';x_1't^+,x_2't'^+)$ [Eq.~\eqref{eq:rev5}], gives the change of the density matrix induced by external perturbation $U(x_2',x_2;t')$,
\begin{equation}
\delta\rho(x_1,x_1';t) = \int dt'\,dx_2\,dx_2'\; L^R(x_1x_1',t;\,x_2x_2',t')\;U(x_2',x_2;t').
\label{eq:rev4}
\end{equation}
 Because $\delta\rho$ and $U$ keep both space-spin indices, the off-diagonal elements required by exchange-type contributions are retained, with the index order fixed by Eq.~\eqref{eq:rev3} and its equivalent form, Eq.~\eqref{eq:revC2}.

The response $L^R$ is still a four-point object, but its action on a given source follows directly from real-time propagation. For a Hermitian source, $U(x,x')=[U(x',x)]^*$, we perturb the system with the weak impulse $\lambda U\delta(t)$, propagate the one-body density matrix $\rho^\lambda(t)$ with a mean-field Hamiltonian, and compare it with the stationary reference $\rho_0$. The response, defined as the induced density matrix per unit kick strength, is
\begin{equation}
R(x,x';t)\equiv[L^RU](x,x';t)
=\lim_{\lambda\to0}\frac{\rho^\lambda(x,x';t)-\rho_0(x,x')}{\lambda}.
\label{eq:rev6}
\end{equation}

During the propagation, only the induced Hartree, Fock, or Hartree--Fock terms of the mean-field Hamiltonian that define the chosen kernel are updated. Their change defines the response kernel $K$ through $\delta H^{\rm MF}_{\rm ind}=K\delta\rho$, and $K=i\Xi$ for the instantaneous $\Xi$ chosen above, in the density-matrix index order (Appendix~\ref{sec:contour_conventions}). Linearizing the feedback between $\delta\rho$ and $\delta H^{\rm MF}_{\rm ind}$ about $H_0$ gives a Bethe--Salpeter-type equation for the retarded density-matrix response,
\begin{equation}
L^R=L_0^R+L_0^RKL^R,
\label{eq:BSE_TDHF}
\end{equation}
where $L_0^R$ is the independent-particle response of $H_0$, and products imply integration over intermediate pairs of space-spin indices and over time. With the Hartree term of $K$ alone, Eq.~\eqref{eq:BSE_TDHF} is the random-phase approximation, and the exchange term alone sums the electron--hole ladder. In every case, the propagation of Eq.~\eqref{eq:rev6} evaluates $L^RU$ without constructing $L^R$ or $K$ (Appendix~\ref{sec:response_proof}), and once $K$ is chosen this step introduces no further approximation in the linear-response limit.

Real-time propagation is well established for response functions in time-dependent density-functional theory \cite{Onida2002,RungeGross1984,Bertsch2000}, including stochastic implementations with local and hybrid kernels \cite{Gao2015,Zhang2020StochasticRSHResponse,Sereda2024SparseTDHybrid} and calculations of spin waves and Stoner excitations \cite{Savrasov1998,Buczek2011,TancogneDejean2020}. Those approaches compute two-point density or magnetization responses to local perturbations. The present construction instead requires the full density-matrix response to the sources of the self-energy, which Sec.~\ref{sec:nonlocal_sources} identifies and propagates.

Let $R=L^RU$ be the response to one of these sources. At the closing vertex, the explicit $\Xi$ turns this response into the retarded action $w^R$ of $\mathcal K$ on the source. For a Hartree-type contraction, $v$ integrates the diagonal of the response into a local potential, and for an exchange-type contraction, it multiplies the response element by element,
\begin{equation}
w^R(x,x';t)=
\begin{cases}
\delta(x,x')\displaystyle\int dx''\,v(\mathbf r,\mathbf r'')\,R(x'',x'';t), & \text{Hartree},\\[1.5ex]
v(\mathbf r,\mathbf r')\,R(x,x';t), & \text{exchange}.
\end{cases}
\label{eq:rev10}
\end{equation}
Equation~\eqref{eq:rev10} does not show the sign of the vertex. An exchange-type vertex carries a factor of $-1$ relative to a Hartree-type one, both at the source and at the contraction (Appendix~\ref{sec:contour_conventions}), so the two factors cancel when both vertices are of exchange type.

Propagation yields the retarded action, whereas Eq.~\eqref{eq:rev3} requires the time-ordered one. As in stochastic $GW$ \cite{Vlcek2018}, we convert $w^R$ to the time-ordered action $w$ in the frequency domain (Appendix~\ref{sec:time_ordering}).

\subsection{Nonlocal sources and their Hermitian decomposition}
\label{sec:nonlocal_sources}

To include diagrams with an exchange-type source vertex, we use a nonlocal source, which follows from an equivalent form of the exact self-energy, Eq.~\eqref{eq:revC2}, in which $v$ connects the two ends of an off-diagonal one-body pair. This form gives the Fock-type source below. It is equivalent to Eq.~\eqref{eq:rev3} only for the exact $\mathcal L$. Once $\mathcal L$ is approximated, the two forms differ, so the direct and exchange vertices select different diagrams.

We place a delta function at each end of the source, $\delta_{x_0}$ on the one-particle line and $\delta_{x_1}$ at the target point, where $\delta_{x_0}(x)\equiv\delta(x,x_0)$. Each pair of points $(x_1,x_0)$ then gives one direct (Hartree) and one exchange (Fock) source,
\begin{equation}
\begin{aligned}
U^H_{x_1x_0}(x,x')&=\delta(x,x')\int dx''\,v(\mathbf r,\mathbf r'')\,\delta_{x_1}(x'')\,\delta_{x_0}(x''),\\
U^F_{x_1x_0}(x,x')&=v(\mathbf r,\mathbf r')\,\delta_{x_1}(x)\,\delta_{x_0}(x').
\end{aligned}
\label{eq:rev11}
\end{equation}
In $U^H$, the two delta functions meet at the same point, $x_1=x_0$, and $v$ turns them into a local potential, as in stochastic $GW$. In $U^F$, they sit at opposite ends of the interaction, which gives a nonlocal operator with two independent space-spin arguments.

The Hartree source is real and local, and therefore Hermitian. The Fock source is also real, but it is not symmetric under $x\leftrightarrow x'$ unless $x_1=x_0$, so it is non-Hermitian and cannot be applied as a single unitary kick.

We resolve this by decomposing the source as
\begin{equation}
U=U_++iU_-,\qquad
U_+=\tfrac12(U+U^\dagger),\qquad
U_-=\tfrac{1}{2i}(U-U^\dagger),
\label{eq:rev12}
\end{equation}
where both $U_+$ and $U_-$ are Hermitian. We apply $e^{-i\lambda U_+}$ and $e^{-i\lambda U_-}$ in separate propagations with the same reference and response kernel $K$, which give $R_+=L^RU_+$ and $R_-=L^RU_-$ through Eq.~\eqref{eq:rev6}. By linearity in the source, the desired response is
\begin{equation}
R=R_++iR_-=L^RU_++iL^RU_-=L^RU.
\label{eq:rev13}
\end{equation}
The recombination is exact in the linear-response limit. Each propagation evolves a physical Hermitian density matrix, while the combined response can be non-Hermitian. The construction requires one additional perturbed propagation relative to a Hermitian source and circumvents the application of a non-unitary kick. Further details and an alternative using biorthogonal orbitals are given in Appendix~\ref{sec:fock_kick}.

The time-ordered action $w_{x_1x_0}$ of the source $U_{x_1x_0}$, obtained from the recombined response $R$ of Eq.~\eqref{eq:rev13}, still has to be combined with the remaining one-particle line of Eq.~\eqref{eq:rev3}. Integrating it against the line propagated from $x_0$ gives the correlation self-energy in position space,
\begin{equation}
\Sigma_c(x,x_1;t)=\int dx_0\,dx''\;w_{x_1x_0}(x,x'';t)\;iG_0(x'',x_0;t).
\label{eq:sigma_position}
\end{equation}
Each element of $\Sigma_c$ therefore requires the response to one source for every point $x_0$ along the one-particle line.

\subsection{Choosing the diagram family}
\label{sec:modularity}

The real-time construction of Secs.~\ref{sec:lr_prop} and \ref{sec:nonlocal_sources} evaluates $GW$ and self-energies beyond $GW$, such as SOSEX and $GT^{\rm eh}$, with the same algorithm, and the vertex-corrected $GW\Gamma_x$ is also a member of the family. They differ only in how the Coulomb interaction $v$ enters at three places. The first is the source vertex, which forms $U$ of Eq.~\eqref{eq:rev11} and perturbs the system, and we call it the kick. The second is the kernel $K$ of Eq.~\eqref{eq:BSE_TDHF}, which is set by the induced terms that are updated during the propagation and is absent ($K=0$) when none is updated. The third is the closing vertex, which completes the diagram by forming $w^R$ from the response, as in Eq.~\eqref{eq:rev10}, and we call it the contraction. Each of them can be of direct (Hartree, H) type, of exchange (Fock, F) type, or their combination (HF). The kick sets the initial perturbation, the kernel acts only during the propagation, and the contraction acts only on the propagated response, so the three choices can be made independently, and together they specify the approximation. In this work, the propagated quantity is the one-body density matrix, and we therefore focus on particle--hole diagrams. Every choice yields a retarded response, but not every choice is guaranteed to give a self-energy with the correct sign of $\operatorname{Im}\Sigma_c$ or a positive spectral function, so these properties must be checked for each approximation that is used.

\begin{figure}[tbp]
\centering
\includegraphics[width=\linewidth,height=0.70\textheight,keepaspectratio]{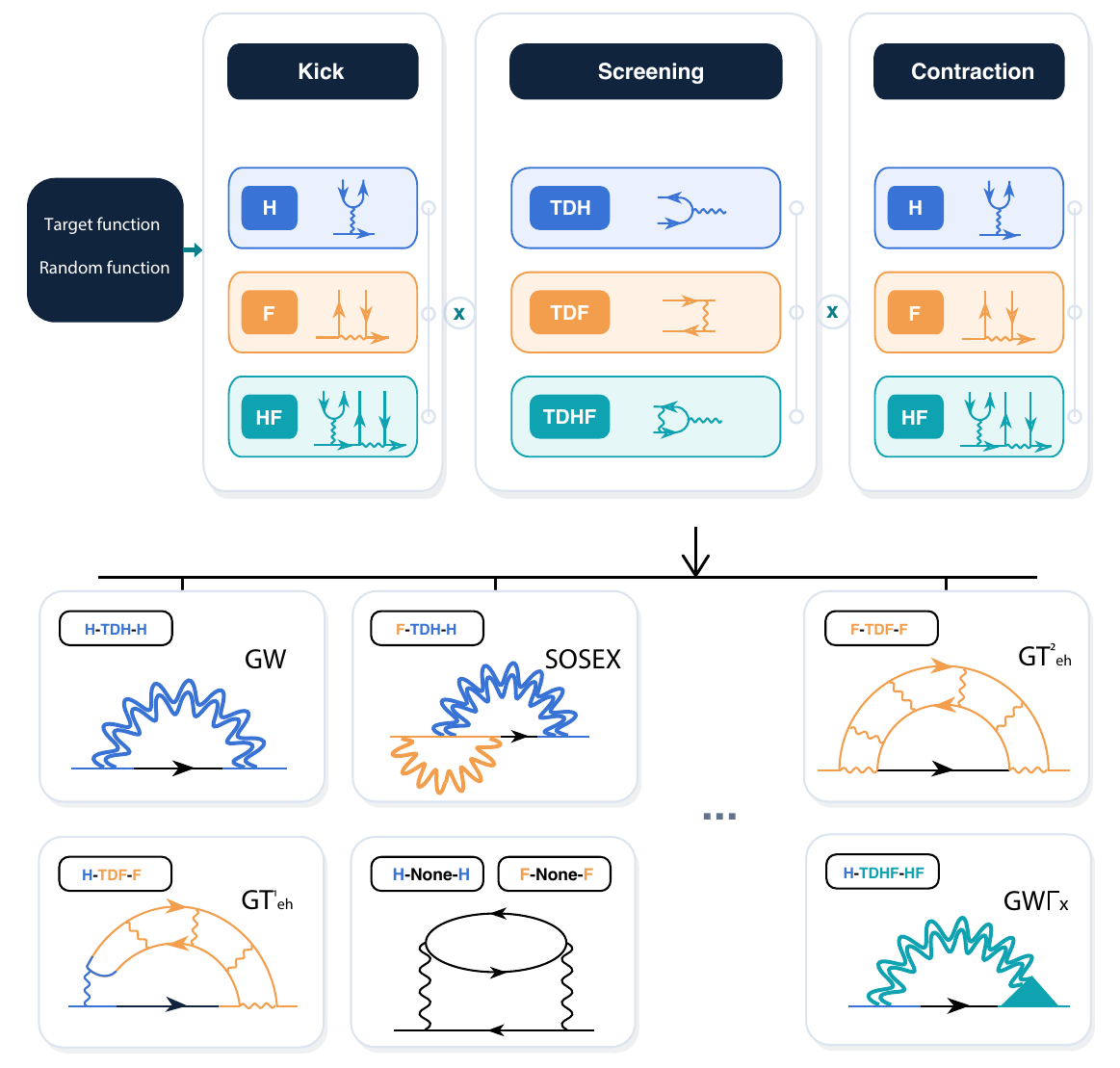}
\caption{Examples of self-energy contributions generated by independent
kick, kernel, and contraction choices. The box on the left denotes the two functions that form the source, which are the target orbital and a random vector in the stochastic sampling of Sec.~\ref{sec:sampling}. H, F, and HF denote Hartree, Fock,
and combined contributions; TD denotes time-dependent propagation, and
None omits the induced kernel. In the text, a label X-TDY-Z in
the figure is written as \dgm{X}{Y}{Z}, and None as 0. The lower diagrams illustrate $GW$, SOSEX,
the two electron--hole ladder contributions \dgm{H}{F}{F} and \dgm{F}{F}{F}, the single bubble,
and $GW\Gamma_x$. Solid directed lines denote $G$, single and double
wavy lines denote bare and screened interactions, and the filled triangle
denotes the exchange vertex $\Gamma_x$. Other vertex and kernel
combinations generate further contributions through
Eq.~\eqref{eq:BSE_TDHF}.}
\label{fig:feynman}
\end{figure}

We label a member of the family by the triple [kick | kernel | contraction], where H, F, and HF in the kernel slot denote TDH, time-dependent Fock (TDF), or time-dependent Hartree--Fock (TDHF) propagation (Sec.~\ref{sec:lr_prop}) and 0 denotes independent-particle propagation ($K=0$). The upper part of Fig.~\ref{fig:feynman} lists the choices for the kick, the kernel, and the contraction from left to right, in the order of the calculation, and the lower part shows the diagrams of the examples discussed below. In the kick and contraction columns, the small diagrams show the two types of vertex. At a Hartree-type vertex the two lines meet at one point, and at an exchange-type vertex they sit at the two ends of the interaction.

The simplest member is [H | H | H], which uses a Hartree source, a TDH kernel, and a Hartree contraction. For this choice, TDH propagation gives the density response in the random-phase approximation. Together with the interaction at the kick and at the contraction, it forms $W_c$, so that $\mathcal K(13;24)=\delta(1,3)\,\delta(2,4)\,W_c(1,2)$, and Eq.~\eqref{eq:rev3} reduces to the $GW$ self-energy, evaluated as in stochastic $GW$ \cite{Vlcek2018,Neuhauser2014,Vlcek2017}. Replacing the Hartree kick by a Fock kick, [F | H | H], connects the same screened interaction through an exchange vertex and gives the second-order screened exchange (SOSEX) contribution \cite{Romaniello2012,Ren2015SOSEX}. Adding exchange to the kernel and the contraction, [H | HF | HF], includes the exchange vertex $\Gamma_x$ of Ref.~\cite{Vlcek2019} and gives the vertex-corrected $GW\Gamma_x$ self-energy.

With a Fock kernel, the propagation generates electron--hole ladders instead of rings, and the [H | F | F] and [F | F | F] members are the two ladder contributions. Their sum, $GT^{\rm eh}$ = [HF\,|\,F\,|\,F], has an exchange-type contraction at one end and the combined Hartree and Fock kick at the other, as in the electron--hole T-matrix self-energy of Ref.~\cite{orlando2023three}.

In the spinful formulation, Hartree-type kicks and contractions couple to the total density and conserve the spin of each electron--hole pair. Exchange-type kicks and contractions, in contrast, act on the spin-resolved density matrix and can couple to electron--hole pairs in which the particle and the hole carry opposite spins. Exchange-type vertices therefore give access to the transverse (spin-flip) channel, in which a quasiparticle scatters off spin waves and Stoner excitations \cite{Muller2016,Muller2019}. For a spin-diagonal self-energy, such as that of a majority-spin hole, this channel enters through a one-particle line of opposite spin.

Different members of the family can contain the same diagram, so the same contribution to the self-energy can be calculated in different ways. The simplest example is the single bubble, the lowest-order term, in which one electron--hole pair propagates without interaction. Both [H | 0 | H] and [F | 0 | F] generate it, and in Sec.~\ref{sec:results} we calculate it both ways for Ar to confirm the consistency of the method.

Since the propagation requires only that the interaction be instantaneous, any such interaction can replace the bare $v$ at the kick, in the kernel, or at the contraction without changing the algorithm. The example used in this work is the screened ladder. Replacing $v$ by a statically screened interaction $W(\omega=0)$ in the electron--hole T-matrix kernel accounts for the screening of the electron--hole attraction, as in deterministic screened-ladder calculations \cite{Muller2019,Nabok2021}. Section~\ref{sec:ni} tests this route for Ni with a constant-dielectric model, and a material-specific static interaction $W_{\rm RPA}(\omega=0)$ would enter in the same way. A frequency-dependent kernel, by contrast, would require memory in the propagation.

\subsection{Stochastic sampling}
\label{sec:sampling}

In practice we need the diagonal matrix element $\langle\phi|\Sigma_c|\phi\rangle$ for a normalized target orbital $\phi$. Projecting Eq.~\eqref{eq:sigma_position} onto $\phi$ turns it into an integral over the two points $x_1$ and $x_0$, and a direct evaluation would need up to two propagations for every pair of grid points. Because the source enters linearly, both integrals can be carried out before the propagation. The integral over $x_1$ is exact and replaces $\delta_{x_1}$ by the target orbital $\phi$. The integral over $x_0$, which runs along the one-particle line, is evaluated stochastically, as in stochastic $GW$ \cite{Vlcek2018,Neuhauser2014,Vlcek2017}. Real random vectors $\bar\zeta$ resolve the identity on average, $\mathbb E[\bar\zeta(x)\bar\zeta(x')]=\delta(x,x')$. The same vector forms the source and generates the propagated state $\zeta(x,t)=\int dx'\,iG_0(x,x';t)\,\bar\zeta(x')$, so that
\begin{equation}
\langle\phi|\Sigma_c(t)|\phi\rangle
=\mathbb E_{\bar\zeta}\big[\langle\phi|w_{\bar\zeta}(t)|\zeta(t)\rangle\big],
\qquad
U_{\bar\zeta}=\int dx_1\,dx_0\,\phi(x_1)\,\bar\zeta(x_0)\,U_{x_1x_0},
\label{eq:response_selfenergy_bridge}
\end{equation}
where $U_{x_1x_0}$ is the Hartree or Fock source of Eq.~\eqref{eq:rev11}, so that $U_{\bar\zeta}$ is Eq.~\eqref{eq:rev11} with $\delta_{x_1}$ replaced by $\phi$ and $\delta_{x_0}$ by $\bar\zeta$, and $w_{\bar\zeta}$ is the time-ordered action obtained from $U_{\bar\zeta}$. Each sample therefore requires at most two Hermitian propagations for a single source, and no four-point quantity is formed. As in stochastic $GW$ and its vertex-corrected extension \cite{Vlcek2018,Vlcek2019}, the sampled self-energy is expected to be self-averaging, that is, its statistical fluctuation per sample does not increase with system size, so the number of samples need not grow. In the tests of Sec.~\ref{sec:results}, the wall time per sample grows approximately linearly with system size. Appendix~\ref{sec:stochastic_method} gives the sampling details, including the explicit form of $\zeta$ and the statistical and finite-sample errors.

\FloatBarrier

\section[Numerical examples]{Numerical examples}
\label{sec:results}

The numerical examples first establish that the nonlocal Fock source is treated correctly. For this purpose we use a diagram that the Hartree and Fock sources must both reproduce, so that the two calculations can be compared directly. We then show how the choice of the family member changes the self-energy by comparing $GW$, $GW$+SOSEX, and $GT^{\rm eh}$ for the Ar atom, and we test the stochastic SOSEX correction against deterministic results for a set of atoms and small molecules. These tests use the bare Coulomb interaction at the kick, in the kernel, and at the contraction. Finally, we apply the framework to the spin-resolved $GT^{\rm eh}$ self-energy of bulk Ni, where we examine the spin-flip channel and the computational scaling.

\subsection{Validation in Ar and small molecules}
\label{sec:ar}

\begin{figure}[tbp]
\centering
\includegraphics[width=\linewidth,height=0.5\textheight,keepaspectratio]{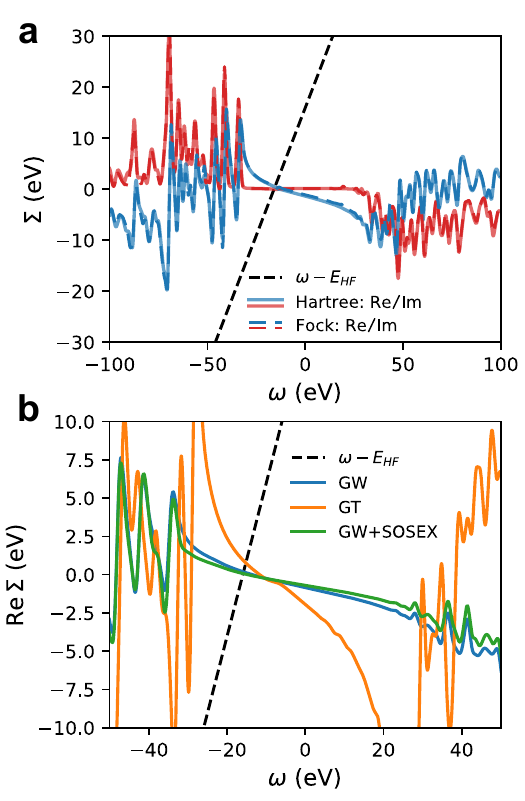}
\caption{Self-energy tests for the Ar HOMO. (a) Real (blue) and imaginary
(red) parts of the single-bubble self-energy from Hartree (solid) and
Fock (dashed) sources, corresponding to \dgm{H}{0}{H} and \dgm{F}{0}{F}.
(b) Real parts of the $GW$ (blue),
$\GTeh$ (orange), and $GW$+SOSEX (green) self-energies from a Hartree--Fock
reference. The $\GTeh$ curve is \dgm{HF}{F}{F} and includes the
single bubble. Black dashed
lines show $\omega-E_{\mathrm{HF}}$, with $E_{\mathrm{HF}}=-15.943$ eV.
The panels have different energy ranges and vertical scales. The grid,
propagation, and sample settings are given in Appendix~\ref{sec:methods}.}
\label{fig:ar_single_bubble_self_energy}
\end{figure}

The equivalence of the two sources can be tested directly on the single bubble, which is generated by both [H | 0 | H] and [F | 0 | F] (Sec.~\ref{sec:modularity}). The two calculations must therefore give the same self-energy, although they differ in the source, in the number of propagations, and in the contraction. Figure~\ref{fig:ar_single_bubble_self_energy}(a) compares the single-bubble self-energy of the highest occupied orbital (HOMO) of Ar obtained with the Hartree source, [H | 0 | H], and with the nonlocal Fock source, [F | 0 | F]. The two representations agree in both the real and imaginary parts over the whole frequency range, including the regions where $\Sigma _c$ varies sharply. Their root-mean-square difference is about 2\% of the largest structures, and the positions of the peaks coincide. Each of the two propagations of the Fock source is unitary, so the calculation is as stable as that with the Hartree source. The agreement is consistent with a linear response at the kick strength $\lambda=10^{-4}$ used here. This verifies the nonlocal source and its exchange-type contraction against the established Hartree construction of stochastic $GW$. The agreement also checks the Hermitian decomposition of Sec.~\ref{sec:nonlocal_sources} and the conversion to time ordering for a nonsymmetric source (Appendix~\ref{sec:time_ordering}).

To show how the members of the family differ, Fig.~\ref{fig:ar_single_bubble_self_energy}(b) compares $GW$, $GW$+SOSEX, and $GT^{\rm eh}$ = [HF\,|\,F\,|\,F] on a Hartree--Fock reference, for which static exchange is already included and the quasiparticle (QP) energy solves $E-E_{\rm HF}=\operatorname{Re}\Sigma_c(E)$ with $E_{\rm HF} = -15.94$ eV. The DFT-reference form is given in Appendix~\ref{sec:spectral_convention}, and all QP energies below carry stochastic errors of 0.05 eV. The three approximations share the second-order single bubble, which alone places the QP at $-15.50$ eV, and differ in how it is dressed. In $GW$, the TDH (RPA) series screens the bubble. As a result, $\Sigma _c$ is reduced by roughly a factor of two, its first large structures move away from $E_{\rm HF}$ (beyond about $-33$ and $+34$~eV), and the QP returns toward the reference, to $-15.77$ eV. Adding SOSEX, the exchange counterpart of the $GW$ diagram, changes mainly the amplitudes of these structures and lowers the QP by a further 0.10 eV.

The TDF ladder in $GT^{\rm eh}$ acts in the opposite direction, because its kernel describes the electron--hole attraction without Hartree screening, which lowers the neutral excitation energies and enhances the response. The large structures of $\Sigma _c$ therefore move toward $E_{\rm HF}$ (to about $-23$ and $+9$~eV), and their amplitudes grow. The QP moves to $-15.18$~eV, and the QP weight decreases ($Z\approx0.80$ versus 0.92 in $GW$). A similarly reduced weight and stronger frequency dependence were found for the Ar HOMO in deterministic electron--hole T-matrix calculations \cite{orlando2023three}, and vertex terms in the screening likewise shift spectral features of $\Sigma _c$ to lower energies \cite{Vlcek2019}.

The set of atoms and small molecules tests the stochastic SOSEX correction against deterministic all-electron results \cite{Ren2015SOSEX}. For the vertical ionization energies (IEs) of Ar, CO, N$_2$, LiF, F$_2$, and He, computed from a Perdew--Burke--Ernzerhof (PBE) reference (Table~\ref{tab:gw_sosex_comparison}), SOSEX increases every IE, by 0.50--1.37 eV here and 0.37--1.19 eV in the reference, and the two corrections agree to within a mean absolute deviation (MAD) of 0.19 eV. The absolute IEs differ by a MAD of 0.29 eV both with and without SOSEX, with varying sign. We attribute this mainly to the different numerical representations, pseudopotentials on a real-space grid versus an all-electron basis, because the SOSEX corrections themselves agree more closely.

\FloatBarrier

\subsection{Spin-resolved response and scaling in bulk Ni}
\label{sec:ni}

\begin{figure}[tbp]
\centering
\makebox[\linewidth][c]{\includegraphics[width=1.15\linewidth,height=0.76\textheight,keepaspectratio]{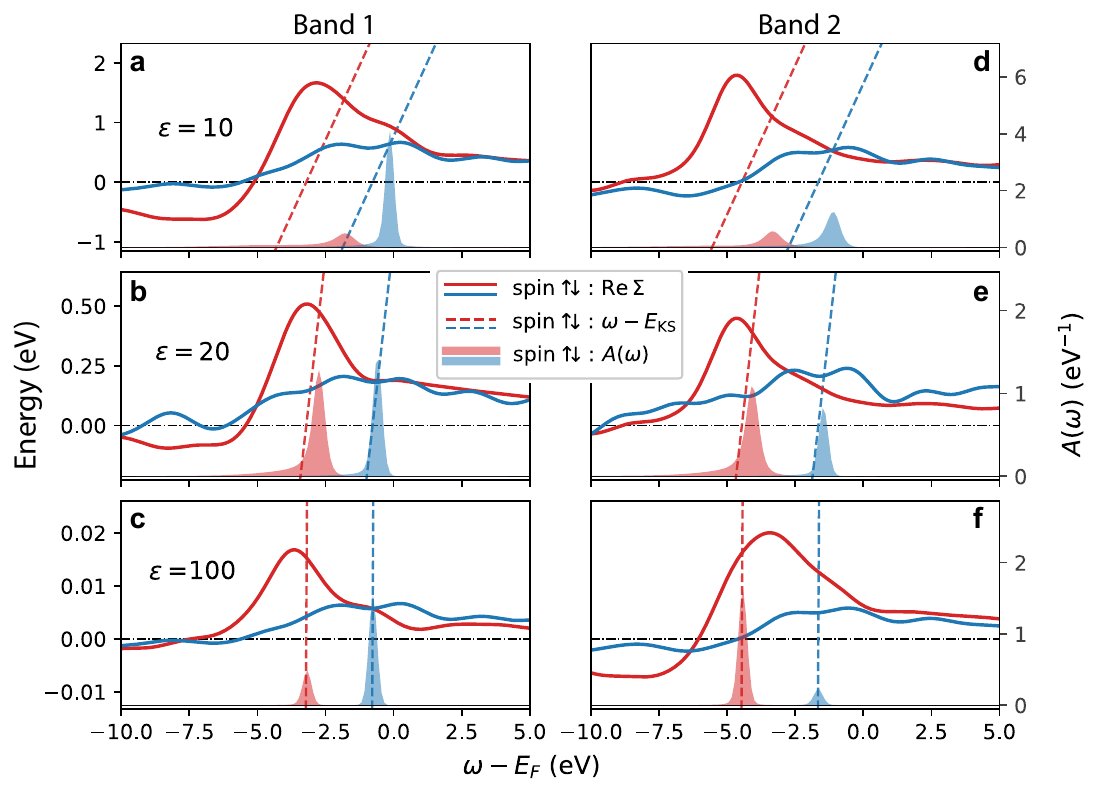}}
\caption{Spin-dependent $\GTeh$ self-energies and spectral functions
for the two highest distinct occupied Ni band levels at the unfolded
primitive-cell $\Gamma$ point, counting a degenerate manifold once
in each spin channel. Band 1, the level closest to $E_F$, is shown in panels (a)--(c), and band 2
in (d)--(f). The model interaction is $W_{\mathrm{model}}=v/\varepsilon$,
with $\varepsilon=10$ in (a,d), 20 in (b,e), and 100 in (c,f).
The reference is LSDA and the supercell contains 500 atoms.
Red and blue denote spin-up (majority) and spin-down (minority) channels. Solid curves show
$\operatorname{Re}\Sigma_c$ and dashed lines show $\omega-E_{\mathrm{KS}}$
on the left axis; shaded profiles show $A_{n\sigma}(\omega)$ in
$\mathrm{eV}^{-1}$ on the right axis. Black dash-dotted lines mark
zero self-energy. Horizontal energies are relative to $E_F$.
Both vertical scales change between rows and are shared between the
two columns within each row. The quasiparticle energies have estimated
stochastic errors below 0.1 eV. Numerical settings are given in
Appendix~\ref{sec:methods}.}
\label{fig:ni_self_energy}
\end{figure}

We next turn to bulk Ni, a prototypical itinerant ferromagnet in which electron--magnon scattering renormalizes the two spin channels differently \cite{Muller2019,Nabok2021}, so it tests the spin-flip channel that the exchange-type vertices open (Sec.~\ref{sec:modularity}). We evaluate the spin-resolved $GT^{\rm eh}$ self-energy with a local spin-density approximation (LSDA) reference for a 500-atom supercell with 5000 valence electrons, for which the QP energies are converged with respect to the supercell size. In this metal, a ladder built from the bare interaction would neglect the strong screening and overestimate the electron--hole binding. We therefore replace $v$ by the adjustable model interaction $W_{\rm model}=v/\varepsilon$ at the kick, in the ladder kernel, and at the contraction, and vary $\varepsilon$ = 10, 20, and 100 to control the interaction strength, from strong to nearly vanishing coupling. $W_{\rm model}$ is a stand-in for metallic screening and not an RPA-screened interaction, but its static form is not a restriction of this test. Deterministic screened-ladder calculations also use the static interaction $W(\omega=0)$ \cite{Muller2019,Nabok2021}, and a material-specific $W_{\rm RPA}(\omega=0)$ would enter the algorithm in the same way as $W_{\rm model}$. Figure~\ref{fig:ni_self_energy} shows in each spin channel the two highest distinct occupied levels among the supercell states that unfold onto the $\Gamma$ point of the primitive cell, with QP energies converged to stochastic errors below 0.1 eV. As in Refs.~\cite{Muller2019,Nabok2021}, the $GT^{\rm eh}$ self-energy is added to the LSDA reference without subtracting $v_{\rm xc}$, because the static, local $v_{\rm xc}$ does not contain the frequency-dependent electron--hole scattering examined here. The spectral functions follow from the Dyson equation with this self-energy, and the settings and the spectral-function convention are given in Appendix~\ref{sec:methods}.

At $\varepsilon$ = 10 and 20, the majority-spin self-energy varies more strongly with energy than the minority-spin one in both bands, and its spectral weight spreads over a broader interval. Since the same scalar interaction acts in both channels, this asymmetry is consistent with the spin selectivity of electron--magnon scattering, in which only majority-spin holes in the occupied states can scatter by emitting spin-flip excitations \cite{Muller2019}. Increasing $\varepsilon$ weakens the self-energy in both channels, and at $\varepsilon$ = 100 the spectral maxima approach the LSDA energies [Fig.~\ref{fig:ni_self_energy}(c,f)], with the remaining spin splitting inherited from the spin-polarized reference. The response depends nonlinearly on the interaction strength. In band~2, the relative heights of the majority and minority quasiparticle peaks are reversed between $\varepsilon=10$ and $\varepsilon=20$ [Fig.~\ref{fig:ni_self_energy}(d,e)], and in band~1 the height of the majority peak is largest at the intermediate strength $\varepsilon=20$ [Fig.~\ref{fig:ni_self_energy}(a)--(c)]. The majority--minority contrast is thus present at both stronger interactions, while assigning individual excitations or comparing with experiment requires a material-specific screened interaction.

\FloatBarrier

\begin{figure}[tbp]
\centering
\includegraphics[width=0.95\linewidth]{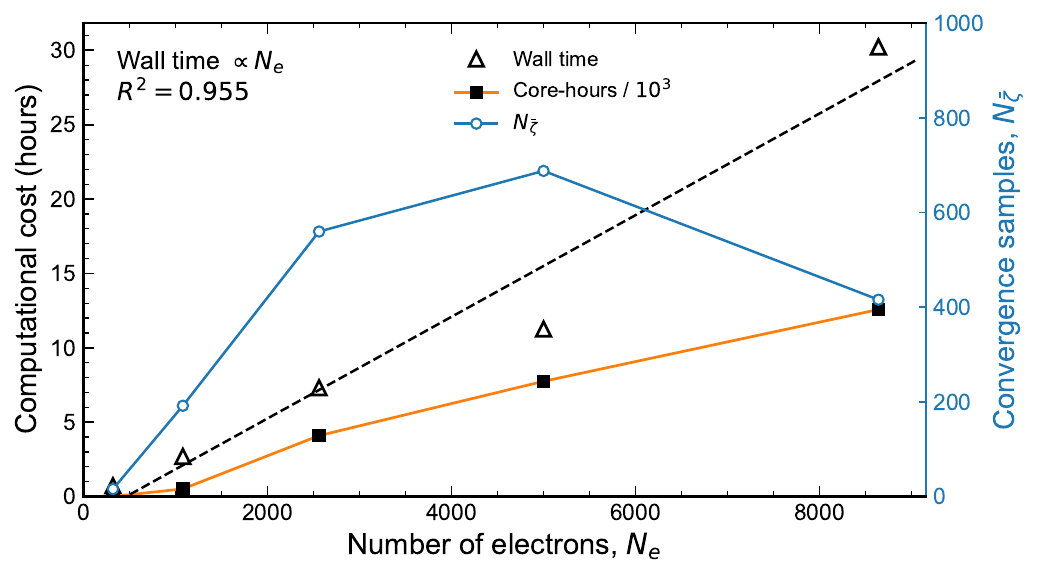}
\caption{Computational cost and source-sampling requirements for
bulk-Ni $\GTeh$ with $\varepsilon=20$ and fixed grid spacing
$\Delta x\simeq0.334$ bohr. Open black triangles show wall time per
single-core sample in hours (left axis); the dashed linear guide has
$R^2=0.955$. Black squares joined in orange show total core-hours
$C=t_sN_{\bar\zeta}$ divided by $10^3$ (left axis). Blue circles give
$N_{\bar\zeta}$ (right axis), the source-sample count required to reduce
the estimated errors in both components of $E_{\mathrm{QP}}$ below
0.05 eV [Eq.~\eqref{eq:scaling_precision}]. The horizontal axis is the
number of valence electrons; convergence in the occupied-space count
$N_\eta$ is checked separately.}
\label{fig:scaling}
\end{figure}

Figure~\ref{fig:scaling} shows the cost of the Ni $GT^{\rm eh}$ calculation at $\varepsilon$ = 20 for supercells of up to $6\times6\times6$ conventional cells, with 864 atoms and 8640 valence electrons. The wall time per source sample grows nearly linearly over this range, with an exponent of $1.09\pm0.06$ in a power-law fit, as expected, because the propagation acts on a fixed number of stochastic occupied states and the cost of each step grows with the size of the grid. The number of sources needed to converge both components of the complex QP energy to 0.05 eV rises over the smaller cells and drops for the largest one, possibly owing to self-averaging \cite{Vlcek2018}, although a single point does not establish a trend. The total core-hours, which combine both factors, increase over the series and reach about $1.3\times10^{4}$ for the largest cell, so the spin-resolved $GT^{\rm eh}$ self-energy remains accessible for a metal with 8640 valence electrons.

\FloatBarrier

\section{Conclusion}

We have developed a unified stochastic real-time framework for self-energies beyond $GW$ that are built from the two-particle correlation function. Decomposition into Hermitian components lets standard real-time propagation treat nonlocal, non-Hermitian sources, while independent choices of kick, kernel, and contraction connect $GW$, SOSEX, and $GT^{\rm eh}$ constructions. The atomic and molecular tests establish internal consistency and reproduce the SOSEX increase of molecular ionization energies. Model-screened Ni calculations resolve distinct spin-channel responses and show approximately linear wall time per source sample up to 8640 valence electrons. The total cost is set by this per-sample cost together with the number of sources needed for the target precision, which depends on self-averaging.

The present scheme uses instantaneous kernels and propagates the one-body density matrix, so it describes particle--hole diagrams with a static electron--hole interaction, and the analytic structure of each new combination of kick, kernel, and contraction must be checked. A next step is to replace the constant-dielectric model by a material-specific interaction calculated within RPA. A static $W_{\rm RPA}(\omega=0)$ can enter an instantaneous $T^{\rm eh}$ kernel, as in screened-ladder calculations \cite{Muller2019,Nabok2021}, with the interaction used consistently at the kick, in the kernel, and at the contraction. Retaining the frequency dependence of $W_{\rm RPA}(\omega )$ would additionally require memory in the response.

Time-dependent hybrid kernels, which combine nonlocal exchange with selected density-functional response terms, would extend the accessible response kernels, and existing stochastic hybrid-response methods \cite{Zhang2020StochasticRSHResponse,Sereda2024SparseTDHybrid} provide the computational ingredients. Variance reduction can lower the cost of the sampling. Real- and energy-space fragmentation has reduced the noise in stochastic ground-state densities, energies, and forces \cite{Chen2021FragmentNoise}, and adapting such strategies to response and self-energy estimators is a natural extension.

\section*{Acknowledgments}

This work was supported by the U.S. Department of Energy, Office of Science, Office of Basic Energy Sciences, Computational and Theoretical Chemistry program under Award Number DE-SC0026045. This research used resources of the National Energy Research Scientific Computing Center, a DOE Office of Science User Facility supported by the Office of Science of the U.S. Department of Energy under Contract No. DE-AC02-05CH11231, using NERSC Award No. BES-ERCAP0032056. The authors used the large language model Claude Opus 5.5
(Anthropic) to revise the language and
organization of the manuscript and to cross-check notation, derivation steps,
and statements against the cited literature. It was not used to generate data,
perform calculations, or produce figures. The authors verified all output and
take full responsibility for the content.

\begin{appendices}
\section{Computational details}
\setcounter{equation}{0}
\label{sec:methods}

\subsection{Computational settings}
\label{sec:calculation_settings}

The calculations were carried out on the CPU-only nodes of the Perlmutter supercomputer at NERSC, each of which has two AMD Milan processors with 64 cores and 512 GB of memory \cite{NERSCPerlmutter}. For isolated systems, the Martyna--Tuckerman treatment suppresses interactions between periodic images \cite{martyna1999reciprocal}. The calculations use FHI pseudopotentials \cite{FuchsScheffler1999}, with ten valence electrons per Ni atom and eight per Ar atom.

All calculations use the time step $\Delta t$ = 0.02 a.u. and the kick strength $\lambda=10^{-4}$. The propagation extends to $T_{\max}$ = 150 a.u. for the molecules of Table~\ref{tab:gw_sosex_comparison} and for Ni, and to $T_{\max}$ = 100 a.u. for the Ar self-energies of Fig.~\ref{fig:ar_single_bubble_self_energy}. A Gaussian window $\exp[-\gamma^2t^2/2]$ with $\gamma = 3/T_{\max}$ is applied before the Fourier transformation over $0\le t\le T_{\max}$. The corresponding damping scales, about 0.54 eV and 0.82 eV, set the energy resolution of the self-energy and are distinct from the stochastic errors of the quasiparticle energies. The grid spacing, time step, and propagation time were converged separately.

The Ar self-energy calculations in Fig.~\ref{fig:ar_single_bubble_self_energy} use a 40 \ensuremath{\times} 40 \ensuremath{\times} 40 grid with $\Delta x$ = 0.3 bohr. Panel (a) uses $N_{\bar{\zeta}}=600$ source samples, and in panel (b) $GW$ and $GW$+SOSEX use 1200 samples and $GT^{\rm eh}$ uses 4160. The occupied density matrix is propagated deterministically in these calculations, and the resulting stochastic errors of the quasiparticle energies are 0.05 eV. The molecular calculations in Table~\ref{tab:gw_sosex_comparison} use the same grid and spacing, the same deterministic propagation of the density matrix, and $N_{\bar{\zeta}}$ = 3200.

The Ni spectra use a 5 \ensuremath{\times} 5 \ensuremath{\times} 5 supercell of the conventional four-atom face-centered-cubic cell, containing 500 atoms and 5000 valence electrons, with lattice parameter $a=3.53$~\AA{}, periodic boundary conditions, and supercell $\Gamma$-point sampling. The quasiparticle energies change by less than 0.1~eV between the $5\times5\times5$ and $6\times6\times6$ supercells. The Fermi--Dirac occupation-smearing parameter is $T_p$ = 0.001 hartree, and fractional occupations are treated as described in Appendix~\ref{sec:stochastic_density_green}. For the model screened interaction we use

\begin{equation}
W_{\rm model}(\mathbf r,\mathbf r') = \frac{v(\mathbf r,\mathbf r')}{\varepsilon}, \qquad \varepsilon = 10,\,20,\,100,
\label{eq:revA1}
\end{equation}
where the dimensionless $\varepsilon$ controls the interaction strength. $W_{\rm model}$ is used only for the Ni $GT^{\rm eh}$ calculations (Sec.~\ref{sec:ni}), and the Ar and molecular calculations use the bare interaction $v$. Figure~\ref{fig:ni_self_energy} uses a 100 \ensuremath{\times} 100 \ensuremath{\times} 100 grid with $\Delta x$ $\simeq$ 0.334 bohr, $N_{\bar{\zeta}}$ = 256 source samples, $N_{\eta}$ = 12 stochastic occupied states, and $N_{\vartheta}$ = 2 exchange samples, which gives stochastic errors of the quasiparticle energies below 0.1 eV.

The scaling series of Fig.~\ref{fig:scaling} uses supercells of $n\times n\times n$ conventional cells with $n=2$ to 6, which contain $4n^3$ Ni atoms and $N_e=40n^3$ valence electrons, up to 8640 for $n=6$. All of them use $\varepsilon$ = 20 and a $(20n)^3$ grid, which keeps $\Delta x\simeq0.334$ bohr. At each size, the source count is chosen to satisfy

\begin{equation}
\max\{\delta_{\rm Re},\,\delta_{\rm Im}\} < 0.05~\text{eV},
\label{eq:scaling_precision}
\end{equation}
where $\delta _{\rm Re}$ and $\delta _{\rm Im}$ are the estimated stochastic errors in the real and imaginary parts of the complex quasiparticle energy $E_{\rm QP}$. A source trajectory takes $t_s$ hours on one CPU core, and independent trajectories run concurrently on different cores, as in stochastic $GW$ \cite{Vlcek2018}, while the time steps within a trajectory remain sequential. The total cost is therefore $C=t_sN_{\bar{\zeta}}$ core-hours. All quoted uncertainties, namely those of the ionization energies, the 0.05 eV criterion of the scaling series, and the 0.1 eV target of the Ni spectra, which is looser because of the cost of the 500-atom supercell, are stochastic sampling errors.

\subsection{Quasiparticle energies and spectral function}
\label{sec:spectral_convention}

For the DFT-based calculations, the LDA or PBE exchange-correlation potential remains fixed in the Kohn--Sham reference Hamiltonian. With the Hartree potential held at its reference value, the self-energy correction to that reference in the $GW$ and $GW$+SOSEX calculations is $\Sigma_x+\Sigma_c-v_{\rm xc}$, where $\Sigma_x$ is the static Fock exchange, $\Sigma_c$ the correlation self-energy, and $v_{\rm xc}$ the reference exchange-correlation potential. For a consistent Hartree--Fock reference, its static exchange is already included and the correction reduces to $\Sigma _c$. The $GT^{\rm eh}$ self-energy of Ni is added directly to the LSDA reference (Sec.~\ref{sec:ni}).

For a normalized target orbital $\phi_{n\sigma}$, Figure~\ref{fig:ni_self_energy} uses the spectral function defined by the retarded Green's function,

\begin{equation}
A_{n\sigma}(\omega) = -\frac{1}{\pi}\,\mathrm{Im}\,G^R_{n\sigma}(\omega), \qquad \int_{-\infty}^{\infty} A_{n\sigma}(\omega)\,d\omega = 1.
\label{eq:revA3}
\end{equation}

The Green's function follows from the Dyson equation in the diagonal approximation, $G^R_{n\sigma}(\omega)=[\omega-\epsilon_{n\sigma}-\Sigma_{c,n\sigma}(\omega)]^{-1}$, where $\epsilon_{n\sigma}$ is the LSDA eigenvalue and $\Sigma_{c,n\sigma}$ is the retarded $GT^{\rm eh}$ correlation self-energy of the orbital $\phi_{n\sigma}$, which is added to the LSDA reference as described in Sec.~\ref{sec:ni}. The integral in Eq.~\eqref{eq:revA3} is the sum rule for the complete spectrum of the orbital, including electron removal and addition \cite{FreericksTurkowski2009}, so a single quasiparticle peak or the finite energy window of Fig.~\ref{fig:ni_self_energy} need not carry unit weight. Peak widths also depend on the finite-time window of Appendix~\ref{sec:calculation_settings} and on numerical broadening, in addition to the interaction effects.

\section{Stochastic method}
\setcounter{equation}{0}
\label{sec:stochastic_method}

This appendix gives the details of the stochastic sampling of Sec.~\ref{sec:sampling}, which follows stochastic $GW$ \cite{Vlcek2018,Neuhauser2014,Vlcek2017}. It follows one sample through the calculation, from the random vectors and the one-particle line (Appendix~\ref{sec:stochastic_basis}) and the stochastic occupied states (Appendix~\ref{sec:stochastic_density_green}) to the source and its propagation (Appendix~\ref{sec:fock_kick}), the contraction (Appendix~\ref{sec:contraction_signs}), and the time-ordered action and the estimator of the self-energy (Appendix~\ref{sec:time_ordering}).

\subsection{Random vectors and the one-particle line}
\label{sec:stochastic_basis}

On a real-space grid, we choose independent random signs for every grid point and spin component $x=(\mathbf r,\sigma)$ \cite{Vlcek2018,Neuhauser2014},

\begin{equation}
\bar\zeta(x) = \pm (dV)^{-1/2},
\label{eq:revB4}
\end{equation}
where the signs have equal probability and $dV$ is the grid-cell volume. These vectors satisfy an ensemble identity, rather than sample-by-sample orthogonality,

\begin{equation}
\mathbb{E}\big[\bar\zeta(x)\,\bar\zeta^*(x')\big] = (dV)^{-1}\,\delta_{x,x'},
\label{eq:revB5}
\end{equation}
where $\delta_{x,x'}=\delta_{\mathbf r,\mathbf r'}\delta_{\sigma,\sigma'}$ is a Kronecker delta on the grid, so that Eq.~\eqref{eq:revB5} is the discrete form of the identity $\mathbb E[\bar\zeta(x)\bar\zeta(x')]=\delta(x,x')$ of Sec.~\ref{sec:sampling}. With the grid volume included in the inner product, the identity operator is approximated by

\begin{equation}
\hat I \simeq \frac{1}{N_{\bar\zeta}}\sum_{a=1}^{N_{\bar\zeta}} |\bar\zeta_a\rangle\langle\bar\zeta_a|.
\label{eq:revB6}
\end{equation}

The vectors $\bar\zeta$ and the reference orbitals are real in the present calculations, but the propagated states are complex, so the complex conjugates are kept in the formulas of this appendix.

Projecting each vector onto the unoccupied space and propagating it forward in time, or onto the occupied space and propagating it backward, with the reference Hamiltonian $H_{0}$ gives the state $\zeta(x,t)$ of Sec.~\ref{sec:sampling},
\begin{equation}
\zeta(x,t) = \begin{cases} -\langle x|e^{-iH_0 t}\hat f_0|\bar\zeta\rangle, & t<0,\\ \langle x|e^{-iH_0 t}(\hat I-\hat f_0)|\bar\zeta\rangle, & t>0. \end{cases}
\label{eq:revB19}
\end{equation}
where $\hat f_0=\sum_n f_n|\phi_n\rangle\langle\phi_n|$ is the occupation operator of the reference, with the occupations $f_n$ given in Appendix~\ref{sec:stochastic_density_green}. The minus sign on the hole branch is the fermionic time-ordering sign, as in Eqs. (4)--(6) of Ref. \cite{Vlcek2018}, and the states are propagated with the split-operator method. The average of the resulting dyads represents the reference Green's function,
\begin{equation}
iG_0(x,x';t) = \mathbb{E}_{\bar\zeta}\big[\zeta(x,t)\,\bar\zeta^*(x')\big].
\label{eq:revB1}
\end{equation}

Inserting Eq.~\eqref{eq:revB1} into Eq.~\eqref{eq:sigma_position} and projecting onto $\phi$ gives Eq.~\eqref{eq:response_selfenergy_bridge}, with the matrix element $\langle\phi|w_{\bar\zeta}(t)|\zeta(t)\rangle=\int dx\,dx'\,\phi^*(x)\,w_{\bar\zeta}(x,x';t)\,\zeta(x',t)$ and the time-ordered action of the sampled source

\begin{equation}
w_{\bar\zeta}(x,x';t) = \int dy\,dy'\;\mathcal{K}(x,x';y',y;t)\;\bar\zeta^*(y)\,\phi(y'),
\label{eq:revB3}
\end{equation}
where the order of $y'$ and $y$ follows from the four arguments of $\mathcal K$ in Eq.~\eqref{eq:rev3}. For each sample, $\mathcal{K}$ acts only on the product of $\phi$ and $\bar{\zeta}^{*}$, which together with $v$ forms the source $U_{\bar{\zeta}}$ of Eq.~\eqref{eq:response_selfenergy_bridge}. The response to $U_{\bar{\zeta}}$ is obtained by propagation (Appendix~\ref{sec:fock_kick}), and the contraction (Appendix~\ref{sec:contraction_signs}), followed by the conversion to time ordering (Appendix~\ref{sec:time_ordering}), turns it into $w_{\bar\zeta}$. Each sample is therefore a single linear-response problem, and the average in Eq.~\eqref{eq:response_selfenergy_bridge} runs over $N_{\bar{\zeta}}$ independent samples, with the same $\bar{\zeta}$ entering both $w_{\bar\zeta}$ and $\zeta$.

\subsection{Stochastic occupied states}
\label{sec:stochastic_density_green}

In addition to the vectors $\bar\zeta$ of Appendix~\ref{sec:stochastic_basis}, we use separate stochastic ensembles for the occupied manifold and for the compression of the response, following the sampling strategy of Ref.~\cite{Vlcek2018}, and a further ensemble of random phases for the exchange operator, defined below. The present calculation differs from the two-point TDH construction of that work in the nonlocal density-matrix response and in the contraction at the closing vertex.

For Ni, the occupations are the Fermi--Dirac factors $f_n = [1 + e^{(\epsilon_n-\mu)/T_p}]^{-1}$ of the reference eigenvalues $\epsilon _n$, where $T_p$ = 0.001 hartree is the smearing energy and the chemical potential $\mu$ is fixed by $\sum_n f_n = N_e$. The references with integer occupations use $f_n=0$ or 1. With the occupation operator $\hat{f}_{0}$ of Appendix~\ref{sec:stochastic_basis}, stochastic occupied states are generated from random vectors $\bar{\eta}$ independent of $\bar{\zeta}$,

\begin{equation}
|\eta\rangle = \hat f_0^{1/2}|\bar\eta\rangle = \sum_n \sqrt{f_n}\,|\phi_n\rangle\langle\phi_n|\bar\eta\rangle.
\label{eq:revB14}
\end{equation}

For integer occupations, $\hat{f}_{0}$ reduces to the projector $\hat{P}$ onto the occupied space, which recovers Eq. (7) of Ref. \cite{Vlcek2018}, and for smeared occupations the sum also includes the partially occupied states. The square root ensures that the dyad in Eq.~\eqref{eq:revB15} reproduces $\rho _{0} = \hat{f}_{0}$. The sum in Eq.~\eqref{eq:revB14} can be evaluated directly when the reference eigenstates are available, or by filtering without explicit eigenstates. Direct evaluation costs $O(N_{\rm states} N_g)$ per random vector, where $N_{\rm states}$ is the number of states with non-negligible occupations and $N_g$ is the number of spatial grid points. This preparation is done once, and its cost, which is formally quadratic when both factors grow with the system size, is separate from the cost of the propagation. With these vectors,
\begin{equation}
\rho_0(x,x') = \mathbb{E}_{\bar\eta}\big[\eta(x)\,\eta^*(x')\big].
\label{eq:revB15}
\end{equation}
Each of the two factors of this dyad carries $\hat f_0^{1/2}$, whereas the full factors $\hat f_0$ and $\hat I-\hat f_0$ appear in Eq.~\eqref{eq:revB19}, because the second vector of the dyad in Eq.~\eqref{eq:revB1}, $\bar\zeta^*$, is not filtered.

A finite ensemble of $N_\eta$ such states is propagated with the selected mean-field Hamiltonian (Appendix~\ref{sec:fock_kick}) and gives

\begin{equation}
\rho^\lambda_N(x,x';t) = \frac{1}{N_\eta}\sum_{j=1}^{N_\eta}\eta^\lambda_j(x,t)\,\eta^{\lambda*}_j(x',t).
\label{eq:revB16}
\end{equation}

Because $x$ includes the spin, no closed-shell factor of two appears. A finite set of $N_{\eta}$ such states is stationary only on average, so its density matrix fluctuates even without a kick. We therefore propagate an unperturbed trajectory $\rho^{(0)}(t)$ from the same vectors $\bar{\eta}$, in addition to the perturbed propagations counted in Sec.~\ref{sec:sampling}, and subtract it in place of the static $\rho _{0}$ in Eq.~\eqref{eq:rev6} (Appendix~\ref{sec:fock_kick}). Because the perturbed and unperturbed trajectories start from the same vectors, their common sampling noise largely cancels in the difference. This correlated sampling is essential, because the difference is divided by the small kick strength $\lambda$. It reduces the variance, but because the propagation is nonlinear in the sampled density matrix, a finite $N_{\eta}$ also introduces a small bias, which vanishes as $N_{\eta}$ increases (Appendix~\ref{sec:response_proof}).

The trace of the sampled density matrix equals $N_e$ only in the limit of a large ensemble and fluctuates for a finite sample. The propagation conserves the trace, and all trajectories start from the same random vectors $\bar{\eta}$, so the fluctuation is common to them, and no renormalization to $N_e$ is applied, unlike in Ref. \cite{Vlcek2018}.

The instantaneous exchange operator is sampled with random-phase combinations of the occupied states \cite{Neuhauser2016StochasticRSH,Vlcek2019},

\begin{equation}
\vartheta_k(x,t) = \frac{1}{\sqrt{N_\eta}}\sum_{j=1}^{N_\eta} e^{i\theta_{kj}(t)}\,\eta_j(x,t), \qquad k = 1,\dots,N_\vartheta,
\label{eq:revB17}
\end{equation}
where the phases $\theta_{kj}$ are independent and uniformly distributed on $[0,2\pi)$. For fixed $\eta _j$, the average over the phases gives

\begin{equation}
\mathbb{E}_\theta\big[\vartheta_k(x,t)\,\vartheta_k^*(x',t)\big] = \frac{1}{N_\eta}\sum_j \eta_j(x,t)\,\eta_j^*(x',t),
\label{eq:revB18}
\end{equation}
so that $N_{\vartheta}^{-1}\sum_k|\vartheta_k\rangle\langle\vartheta_k|$ samples the occupied density matrix that enters the exchange operator. The occupation weights are already contained in $\eta _j$, and no further factors appear.

\subsection{Source, kick, and propagation}
\label{sec:fock_kick}

With $\delta_{x_1}$ replaced by the target orbital $\phi$ and $\delta_{x_0}$ by the random vector $\bar\zeta$ (Sec.~\ref{sec:sampling}), the first line of Eq.~\eqref{eq:rev11} gives the Hartree source of a sample, which is the local potential of stochastic $GW$ and is applied as a single Hermitian kick. The second line gives the Fock source of a sample (note that $x=(\mathbf r,\sigma)$),

\begin{equation}
U_{\bar\zeta}(x,x') = v(\mathbf r,\mathbf r')\,\phi(x)\,\bar\zeta^*(x').
\label{eq:revB7}
\end{equation}

Equation~\eqref{eq:revB7} is written without the sign of the exchange-type source vertex, which is given after Eq.~\eqref{eq:revB12}, and for Ni the interaction $v$ is replaced by $W_{\rm model}$ of Eq.~\eqref{eq:revA1}, here and in Eqs.~\eqref{eq:revB12} and \eqref{eq:revB13}. The order of the two indices of the Fock source, the first on the target orbital and the second on the random vector, is the order used throughout.

Because $U_{\bar{\zeta}}$ is non-Hermitian, it is resolved into the two Hermitian operators $U_+$ and $U_-$ of Eq.~\eqref{eq:rev12}. For a real symmetric interaction, $U_{\bar{\zeta}}$ and its adjoint act on an orbital as

\begin{equation}
(U_{\bar\zeta}\phi_n)(x) = \phi(x)\int dx'\, v(\mathbf r,\mathbf r')\,\bar\zeta^*(x')\,\phi_n(x'),
\label{eq:revB8}
\end{equation}

\begin{equation}
(U^\dagger_{\bar\zeta}\phi_n)(x) = \bar\zeta(x)\int dx'\, v(\mathbf r,\mathbf r')\,\phi^*(x')\,\phi_n(x'),
\label{eq:revB9}
\end{equation}
from which $U_+\phi _n$ and $U_-\phi _n$ follow by Eq.~\eqref{eq:rev12}. An impulsive perturbation $\lambda U_\pm\delta (t)$ gives

\begin{equation}
|\phi^\lambda_{\pm n}(0^+)\rangle = e^{-i\lambda U_\pm}|\phi_n\rangle = |\phi_n\rangle - i\lambda U_\pm|\phi_n\rangle + O(\lambda^2).
\label{eq:revB10}
\end{equation}
Because $U_+$ and $U_-$ are Hermitian, each kick is unitary and preserves orbital orthonormality.

The kicked orbitals are then propagated with the mean-field Hamiltonian, in which the kernel choice determines which induced terms are updated,

\begin{equation}
H^{{\rm MF},\lambda}(t) = H_0 + a_H\,\Delta v^\lambda_H(t) + a_F\,\Delta v^\lambda_x(t),
\label{eq:revB13}
\end{equation}
where $\Delta v^{\lambda}_{H/x} = v_{H/x}[\rho^\lambda(t)] - v_{H/x}[\rho_0]$, with $v_H$ and $v_x$ of Eqs.~\eqref{eq:revC7} and \eqref{eq:revC8}. To first order in $\lambda$, the selected terms are the induced change $\delta H^{\rm MF}_{\rm ind}=K\delta\rho$ of Sec.~\ref{sec:lr_prop}, where $K$ consists of the corresponding terms of Eq.~\eqref{eq:rev9}. The selectors $(a_H, a_F)$ are (1, 0) for TDH, (0, 1) for TDF, (1, 1) for TDHF, and (0, 0) for independent-particle propagation. With the unperturbed trajectory propagated and subtracted in the same way, this density-difference prescription keeps the LDA or PBE exchange-correlation potential at its reference value and adds only the selected induced terms, and no self-consistent Hartree--Fock ground state is assumed.

Propagation of the kicked orbitals with this Hamiltonian gives the Hermitian density matrices $\rho^\lambda_\pm(x,x';t)=\sum_n f_n\,\phi^\lambda_{\pm n}(x,t)\,\phi^{\lambda*}_{\pm n}(x',t)$. As in Eq.~\eqref{eq:rev13}, linearity of the response then gives the retarded response to the original source,

\begin{equation}
R_{\bar\zeta}(x,x';t) = \lim_{\lambda\to0}\left[\frac{\rho^\lambda_+-\rho^{(0)}}{\lambda} + i\,\frac{\rho^\lambda_--\rho^{(0)}}{\lambda}\right](x,x';t), \qquad t>0,
\label{eq:revB11}
\end{equation}
where $\rho^{(0)}$ is subtracted separately from each of the two propagations. For an exact stationary reference it is the static $\rho_{0}$, and for a stochastic occupied ensemble it is the unperturbed trajectory of Appendix~\ref{sec:stochastic_density_green}. The two baseline-subtracted responses enter with coefficients 1 and $i$, so the reconstructed response carries the original source amplitude and is non-Hermitian, as is the source. At a finite kick strength, the forward difference leaves a truncation error of order $\lambda$. Alternatively, the response to $U_{\bar{\zeta}}$ can be obtained from a single propagation of biorthogonal left and right orbitals kicked by $e^{-i\lambda U_{\bar\zeta}}$ and $e^{-i\lambda U^\dagger_{\bar\zeta}}$. This route is equivalent in linear response, but its non-Hermitian generator makes the propagation non-unitary. We found the Hermitian decomposition numerically more stable and use it for all reported results.

\subsection{Contraction and signs}
\label{sec:contraction_signs}

The contraction then follows Eq.~\eqref{eq:rev10}. For the exchange-type contraction,

\begin{equation}
w^R_{\bar\zeta}(x,x';t) = v(\mathbf r,\mathbf r')\,R_{\bar\zeta}(x,x';t),
\label{eq:revB12}
\end{equation}
and for the Hartree-type contraction the diagonal of $R_{\bar\zeta}$ is integrated with $v$, as in the first line of Eq.~\eqref{eq:rev10}. Equations~\eqref{eq:revB7} and \eqref{eq:revB12} are written without the signs of the vertices. Relative to a Hartree-type vertex, an exchange-type vertex carries a factor of $-1$ at the source and at the contraction. At the source it is the overall sign of the second line of Eq.~\eqref{eq:revC2} relative to Eq.~\eqref{eq:contour_self_energy}, and at the contraction it is the sign of the exchange term of $K$ in Eq.~\eqref{eq:rev9}. The two factors cancel for a Fock source with an exchange-type contraction, as in [F | 0 | F] and [F | F | F], which is why no sign appears in Eqs.~\eqref{eq:revB7} and \eqref{eq:revB12}. A member with one Hartree-type and one exchange-type vertex, such as [F | H | H] or [H | F | F], enters with an overall factor of $-1$.

All quantities in this appendix depend on a single relative time, which relies on the kernels of the propagation being instantaneous. For a Hartree-type contraction, $w_{\bar\zeta}$ is local and reduces to the induced potential of stochastic $GW$, whereas an exchange-type contraction leaves two independent coordinates in $w_{\bar\zeta}$.

\subsection{Projection, time ordering, and the estimator}
\label{sec:time_ordering}

The propagation gives the response $R_{\bar{\zeta}} = L^RU_{\bar{\zeta}}$, and the contraction of Eq.~\eqref{eq:rev10} turns it into $w^R_{\bar{\zeta}}$, the retarded counterpart of the time-ordered action $w_{\bar\zeta}$ of Eq.~\eqref{eq:revB3}. To reduce storage, we introduce independent real stochastic vectors $\xi$ with $\mathbb E_\xi[|\xi\rangle\langle\xi|] = \hat{I}$ and store the projected coefficients

\begin{equation}
w^R_{a\xi}(t) = \int dx\,dx'\,\phi^*(x)\,w^R_a(x,x';t)\,\xi(x'),
\label{eq:revB20}
\end{equation}
where $a$ labels the source sample and $N_{\xi}$ is the number of projection vectors. This projection is the density-matrix analogue of the stochastic compression of the response in Sec. VI A of Ref. \cite{Vlcek2018}.

Following Ref. \cite{Vlcek2018}, the vectors $\xi$ are sparse, each being nonzero, with entries $\pm (dV)^{-1/2}$, only on $N_s$ randomly chosen points out of the $N_b$ space-spin grid points. They are rescaled by $q_{\xi} ^{-1/2}$, where $q_{\xi} = N_s/N_b$, so that $\mathbb E_\xi[|\xi\rangle\langle\xi|] = \hat{I}$. We use $N_{\xi}$ = 5000 and $q_{\xi}$ = 0.01, which gives on average 50 samples per space-spin point.

The retarded coefficients are Fourier transformed with the finite-time window of Appendix~\ref{sec:calculation_settings},

\begin{equation}
w^R_{a\xi}(\omega) = \int_0^{T_{\max}} dt\, e^{-\gamma^2t^2/2}\,e^{i\omega t}\,w^R_{a\xi}(t).
\label{eq:revB21}
\end{equation}

The time-ordered coefficients are assembled using the zero-temperature branch prescription of Eq. (17) in Ref. \cite{Vlcek2018}:

\begin{equation}
w_{a\xi}(\omega) = \begin{cases} w^R_{a\xi}(\omega), & \omega>0,\\ [w^R_{a\xi}(\omega)]^*, & \omega<0. \end{cases}
\label{eq:revB22}
\end{equation}

The coefficients at positive frequencies are thus left unchanged, and each coefficient at a negative frequency is replaced by its complex conjugate at the same frequency. This prescription follows from the Lehmann representation of a stationary response. For a detection operator $A$ and a source $B$, the retarded and time-ordered responses are

\begin{equation}
L^{R/T}_{AB}(\omega) = \sum_n\left[\frac{a_n}{\omega-\Omega_n+i0^+} - \frac{b_n}{\omega+\Omega_n\pm i0^+}\right],
\label{eq:revB23}
\end{equation}
with excitation energies $\Omega_n>0$, $a_n = \langle 0|A|n\rangle \langle n|B|0\rangle$, and $b_n = \langle 0|B|n\rangle \langle n|A|0\rangle$, where the upper sign applies to the retarded response and the lower sign to the time-ordered one. For $\omega>0$ the second term is regular, so $L^T = L^R$, and for $\omega<0$ the first term is regular, so $L^T(\omega ) = [L^R(\omega )]^{*}$ provided that $a_n$ and $b_n$ are real. This is the case when $H_{0}$ is real, so that its eigenstates can be chosen real, and $A$ and $B$ are real one-body operators, which need not be symmetric. In the present calculations the reference orbitals, the interaction, and the vectors $\bar{\zeta}$ and $\xi$ are real, so both the nonsymmetric Fock source 
$U_{\bar\zeta}(x,x') = v(\mathbf r,\mathbf r')\,\phi(x)\,\bar\zeta^*(x')$ and the detection in Eq.~\eqref{eq:revB20} are real operators, and Eq.~\eqref{eq:revB22} applies element by element. The linearized mean-field response has the same pole structure, with real residues under the same conditions \cite{Onida2002}. For complex reference orbitals, as at general $k$ points or with spin--orbit coupling, the residues are complex, and the adjoint relation $L^A_{\alpha \beta} (\omega ) = [L^R_{\beta \alpha} (\omega )]^{*}$ in a basis of Hermitian operators must be applied before contraction. The agreement between [H | 0 | H] and [F | 0 | F] in Fig.~\ref{fig:ar_single_bubble_self_energy}(a) provides a numerical check of this prescription. The occupation smearing $T_p$ is a numerical device, so no thermal factor enters this zero-temperature reconstruction.

The prescription is applied to the coefficients of the final, recombined response of Eq.~\eqref{eq:rev13} to the full source $U$. It cannot be applied to the responses $R_+$ and $R_-$ to the two Hermitian parts separately. The time-ordered action is linear in the source whereas the complex conjugation in Eq.~\eqref{eq:revB22} is not, so the rule holds only for a real source, and $U_-$ is imaginary even when $U$ is real.

The inverse transform gives

\begin{equation}
w_{a\xi}(t) = \frac{1}{2\pi}\int_{-\infty}^{\infty} d\omega\, e^{-i\omega t}\,w_{a\xi}(\omega),
\label{eq:revB24}
\end{equation}
and inserting the normalized stochastic identity into Eq.~\eqref{eq:response_selfenergy_bridge} yields

\begin{equation}
\langle\phi|\Sigma_c(t)|\phi\rangle \simeq \frac{1}{N_{\bar\zeta}N_\xi}\sum_{a=1}^{N_{\bar\zeta}}\sum_{b=1}^{N_\xi} w_{a\xi_b}(t)\int dx\,\xi_b^*(x)\,\zeta_a(x,t).
\label{eq:revB25}
\end{equation}

The overlap with $\xi _b$ restores the spatial integration that the projection of Eq.~\eqref{eq:revB20} removed. The four sample counts thus enter at different places, with $N_{\bar{\zeta}}$ sampling the one-particle line and the source, $N_{\eta}$ the occupied states that are propagated, $N_{\vartheta}$ the exchange operator, and $N_{\xi}$ the projection of the response.

With $N_{\eta}$, $N_{\vartheta}$, $N_{\xi}$, and the propagation time held fixed, the cost of propagating one sample grows approximately linearly with the number of grid points, up to the logarithmic factor of the fast Fourier transforms. No four-point quantity and no dense density matrix are stored, because the density matrix is carried by $N_{\eta}$ vectors and the response by $N_{\xi}$ projections. Convergence in $N_{\eta}$ and $N_{\vartheta}$ is checked separately from convergence in $N_{\bar{\zeta}}$, and the remaining numerical parameters, the kick strength $\lambda$ and the propagation time, are converged as described in Appendix~\ref{sec:methods}.

\section{Supporting theory and index conventions}
\setcounter{equation}{0}
\label{sec:supporting_theory}

\subsection{Exact self-energy and equal-time reduction}
\label{sec:contour_conventions}

This appendix derives the exact self-energy of Eq.~\eqref{eq:rev3} and its nonlocal-source form, Eq.~\eqref{eq:revC2}, and it relates the retarded density-matrix response $L^R$ and the kernel $K$ of the main text to the exact contour correlation function $\mathcal L$ and contour kernel $\Xi$. With $G(1,2)=-i\langle T\,\hat\psi(1)\hat\psi^\dagger(2)\rangle$, where $T$ orders operators on the time contour, these are defined as
\begin{equation}
\mathcal{L}(12;1'2') = \frac{\delta G(1,1')}{\delta U(2',2)}, \qquad \Xi(12;1'2') = \frac{\delta \Sigma(1,1')}{\delta G(2',2)},
\label{eq:rev1}
\end{equation}
where $\Sigma$ includes the Hartree, exchange, and correlation parts. The exact contour response obeys the Bethe--Salpeter equation \cite{Onida2002,Strinati1988,orlando2023three},
\begin{equation}
\begin{aligned}
\mathcal{L}(12;1'2') &= \mathcal{L}_0(12;1'2')
+ \mathcal{L}_0(14;1'3)\,\Xi(35;46)\,\mathcal{L}(62;52'),\\
\mathcal{L}_0(12;1'2') &= G(1,2')\,G(2,1').
\end{aligned}
\label{eq:rev2}
\end{equation}

With $\mathcal L(12;1'2')=\delta G(1,1')/\delta U(2',2)=G(1,1')G(2,2')-G_2(12;1'2')$, where $G_{2}$ is the two-particle Green's function and $U$ couples as $\int\hat\psi^\dagger U\hat\psi$, the interaction term in the equation of motion of $G$, taken with respect to its second argument, separates into the Hartree potential and a correlated part. Comparison with the Dyson equation gives the exact identity for the exchange-correlation self-energy $\Sigma_{xc}=\Sigma_x+\Sigma_c$,

\begin{equation}
G(1,4)\,\Sigma_{xc}(4,2) = i\,\mathcal L(1,3;2,3^+)\,v(3,2).
\label{eq:revC1}
\end{equation}

When Eq.~\eqref{eq:rev2} is inserted, the $\mathcal L_0$ term gives the Fock exchange, $\Sigma_x(1,2)=iv(1,2)G(1,2^+)$, and in the remaining term the leftmost factor of $\mathcal L_0$ is $G(1,\cdot)$, which cancels against the $G$ on the left-hand side of Eq.~\eqref{eq:revC1}. This yields Eq.~\eqref{eq:rev3} in explicit form,
\begin{equation}
\begin{aligned} \Sigma_c(12) &= i\,\Xi(15;36)\,\mathcal{L}(64;54^+)\,v(4,2)\,G(3,2) = iG(34)\,\mathcal{K}(13;24),\\ \mathcal{K}(13;24) &= \Xi(15;36)\,\mathcal{L}(67;57^+)\,v(7,4)\,\delta(2,4). \end{aligned}
\label{eq:contour_self_energy}
\end{equation}

With the Hartree part of Eq.~\eqref{eq:revC3} as the kernel at the closing vertex, Eq.~\eqref{eq:contour_self_energy} becomes $\Sigma _c = iGv\chi v$ with $\chi (1, 2) = -i\mathcal{L}(1, 2; 1, 2^{+})$, which is $GW$ when $\chi$ is the RPA response.

Because $G_{2}$ is antisymmetric, $G_{2}(1, 3; 2, 3^{+}) = -G_{2}(1, 3; 3^{+}, 2)$, the same interaction term can be written with exchanged arguments. Using $\mathcal{L}(1, 3; 3^{+}, 2) = G(1, 3^{+})G(3, 2) - G_{2}(1, 3; 3^{+}, 2)$ gives

\begin{equation}
\begin{aligned}
G(1,4)\big[\Sigma_H + \Sigma_c\big](4,2) &= -i\,\mathcal L(1,3;3^+,2)\,v(3,2),\\
\Sigma_c(12) &{}= -i\,\Xi(15;36)\,\mathcal L(64;52)\,v(4,2)\,G(3,4^+).
\end{aligned}
\label{eq:revC2}
\end{equation}

In the first line, $\Sigma_x$ no longer appears, because the term $G(1,3^+)G(3,2)$ has produced it explicitly, and $\Sigma_H$ is generated by $\mathcal L_0$. The second line follows by inserting Eq.~\eqref{eq:rev2} into the first, in the same way as Eq.~\eqref{eq:contour_self_energy} follows from Eq.~\eqref{eq:revC1}. In Eq.~\eqref{eq:contour_self_energy}, $\mathcal L(64;54^+)=\delta G(6,5)/\delta U(4^+,4)$ is the response to a local perturbation at the point 4, which $v(4,2)$ links to the target point 2, one end of the one-particle line $G(3,2)$. In the second line of Eq.~\eqref{eq:revC2}, $\mathcal L(64;52)=\delta G(6,5)/\delta U(2,4)$ is the response to a nonlocal perturbation with one index at the target point 2 and the other at the point 4, one end of the one-particle line $G(3,4^+)$, and $v(4,2)$ connects the two. This is the nonlocal source of Sec.~\ref{sec:nonlocal_sources}. The two forms give the same $\Sigma_c$ for the exact $\mathcal L$ and $\Xi$, and the second carries an overall factor of $-1$ relative to the first.

Because $\rho(x,x';t)=-iG(xt,x't^+)$, the definition of $\mathcal{L}$ gives the change of the density matrix produced by a one-body perturbation $U$ directly, in the form of Eq.~\eqref{eq:rev4}. The equal-time function $\chi(x_1x_1',t;x_2x_2',t')=-i\mathcal L(x_1t,x_2t';x_1't^+,x_2't'^+)$ is the density-matrix response, and its retarded component is the $L^R$ used in Eq.~\eqref{eq:rev4},
\begin{equation}
L^R(x_1x_1',t;\,x_2x_2',t') = -i\,\mathcal{L}^R(x_1t,\,x_2t';\,x_1't^+,\,x_2't'^+).
\label{eq:rev5}
\end{equation}
For the outgoing pair the equal-time limit is exact, since $\rho$ is defined at equal times, and for the incoming pair it holds because $U$ is local in time. Inside the self-energy, the pairs of $\mathcal{L}$ are at equal times only for instantaneous kernels, for which this equal-time component obeys Eq.~\eqref{eq:BSE_TDHF}, as we now show. With $v(1,2)=v(\mathbf r_1,\mathbf r_2)\,\delta(t_1-t_2)$, the Hartree and exchange self-energies are $\Sigma _H(1, 1') = -i\delta (1, 1')\int d3$ $v(1, 3)G(3, 3^{+})$ and $\Sigma _x(1, 1') = iG(1, 1'^{+})v(1, 1')$. The kernel of Eq.~\eqref{eq:rev1} is then

\begin{equation}
\Xi_{\rm HF}(12;1'2') = -i\big[v(1,2)\,\delta(1,1')\,\delta(2,2') - v(1,1')\,\delta(1,2')\,\delta(1',2)\big].
\label{eq:revC3}
\end{equation}

Each term contains one instantaneous interaction and delta functions, so all four time arguments of $\Xi _{\rm HF}$ coincide. In Eq.~\eqref{eq:rev2} this sets $t_{3} = t_{4} = t_{5} = t_{6}$, so that the internal pair of $\mathcal{L}$ and the pair (4, 3) of $\mathcal{L}_{0}$ are at equal times. Taking the external pairs at equal times as well, $t_{1}' = t_{1}^{+}$ and $t_{2}' = t_{2}^{+}$, Eq.~\eqref{eq:rev2} closes on functions of two times. In terms of $\chi = -i\mathcal{L}$ and $\chi _{0} = -i\mathcal{L}_{0}$ at these limits, it becomes

\begin{equation}
\chi = \chi_0 + \chi_0 K \chi, \qquad K = i\,\Xi_{\rm HF},
\label{eq:revC4}
\end{equation}
where each product denotes a space-spin integration and a single contour time integral. In the density-matrix index order, $K = i\Xi _{\rm HF}$ is the kernel $K$ of Eq.~\eqref{eq:rev9}, in which the Hartree term enters with a positive sign and the exchange term with a negative sign. The same steps apply to the direct or exchange term alone and to a kernel in which $v$ is replaced by a static screened interaction, since each remains instantaneous.

Because $K$ is local in time, Langreth's rules for contour products \cite{StefanucciVanLeeuwen2013} give $(\chi _{0}K\chi )^R = \chi _{0}^R$ $K\chi ^R$, so the retarded component obeys $L^R = L_{0}^R$ + $L_{0}^R$ $K$ $L^R$ with $L^R = \chi ^R$, which is Eq.~\eqref{eq:BSE_TDHF} \cite{Onida2002,Strinati1988}. Here $L_{0}^R$ is the independent-particle response of the reference Hamiltonian $H_{0}$ with occupations $f_n$, that is, the $K=0$ solution of Eq.~\eqref{eq:revC9}. Appendix~\ref{sec:response_proof} shows that the linearized propagation solves the same causal equation, which has a unique solution, so the propagated response equals the retarded equal-time component of $\mathcal{L}$.

When the explicit $\Xi$ at the closing vertex of Eq.~\eqref{eq:contour_self_energy} is also instantaneous, no other time components of $\mathcal{L}$ enter the self-energy. In that case $\mathcal L(67;57^+)\,v(7,4)$ is $i$ times the time-ordered response of the density matrix to the Hartree source $v(7,4)$, and $\mathcal K$ is the kernel $K=i\Xi$ applied to this response, apart from the factor $\delta(2,4)$. The closing vertex thus acts on the response as the kernel acts on $\delta\rho$ in Eq.~\eqref{eq:rev9}, with a positive sign for the Hartree term and a negative sign for the exchange term, and Eq.~\eqref{eq:rev10} is its retarded form written without these signs.

\subsection{Density-matrix evolution and linear response}
\label{sec:response_proof}

In each propagation the density matrix is

\begin{equation}
\rho(t) = \sum_n f_n\,|\phi_n(t)\rangle\langle\phi_n(t)|,
\label{eq:revC5}
\end{equation}
with fixed occupations $0\le f_n\le1$ and $\sum_n f_n=N_e$, which include the Fermi--Dirac occupations of the Ni reference. For the chosen mean-field Hamiltonian $H^{\rm MF}[\rho ]$, the orbitals obey

\begin{equation}
i\partial_t|\phi_n\rangle = H^{\rm MF}[\rho]\,|\phi_n\rangle,
\label{eq:revC6}
\end{equation}
so that $i\partial _t\rho = [H^{\rm MF}[\rho ], \rho ]$. Equation~\eqref{eq:revC6} is nonlinear because $H^{\rm MF}$ depends on $\rho$, and its linearization below gives Eq.~\eqref{eq:BSE_TDHF}. Because $H^{\rm MF}$ is Hermitian, and each kick in Appendix~\ref{sec:fock_kick} is Hermitian as well, the evolution is unitary and preserves the orthonormality of the orbitals, the eigenvalues $f_n$ of the density matrix, and the trace $\sum _n f_n = N_e$. The density matrix remains Hermitian, and it is idempotent for integer occupations but not for smeared occupations.

The total density is the diagonal of the density matrix summed over the spin, $n_{\rm tot}(\mathbf r, t) = \sum _{\sigma}\rho (\mathbf r\sigma , \mathbf r\sigma ; t)$, and the Hartree potential and the exchange operator that enter the full Hartree--Fock kernel are

\begin{equation}
v_H[\rho](\mathbf r,t) = \int d\mathbf r'\,v(\mathbf r,\mathbf r')\,n_{\rm tot}(\mathbf r',t),
\label{eq:revC7}
\end{equation}

\begin{equation}
[v_x[\rho]\psi](x,t) = -\int dx'\,v(\mathbf r,\mathbf r')\,\rho(x,x';t)\,\psi(x').
\label{eq:revC8}
\end{equation}

The Hartree potential thus couples to the total density, whereas the exchange operator retains the spin structure of the density matrix.

The kernel is the induced mean-field derivative, $K=\delta H^{\rm MF}_{\rm ind}/\delta\rho$. For the full Hartree--Fock response, its space-spin matrix elements are
\begin{equation}
K(1,2;3,4) = \frac{\delta H^{\rm MF}_{\rm ind}(1,2)}{\delta\rho(3,4)} = \underbrace{v(1,3)\,\delta(1,2)\,\delta(3,4)}_{\text{Hartree}} \;-\; \underbrace{v(1,2)\,\delta(1,3)\,\delta(2,4)}_{\text{exchange}}.
\label{eq:rev9}
\end{equation}
The interaction depends only on the spatial coordinates, and the delta functions carry the spin constraints. The direct term couples to the diagonal of $\delta\rho$ and generates the RPA bubbles, whereas the exchange term acts on $\delta\rho(1,2)$ without transposing its indices and generates the electron--hole ladders. Keeping the direct term, the exchange term, or both gives TDH, TDF, or TDHF propagation, where TDHF denotes a Hartree--Fock response kernel around the chosen reference and not a self-consistent Hartree--Fock ground state. Combining the Hartree term with a statically screened exchange term gives the usual static Bethe--Salpeter kernel.

Let $H_{0}$ be the stationary reference Hamiltonian, $[H_{0}, \rho _{0}]$ = 0. For a self-consistent Hartree--Fock reference, $H_{0} = h_{0}$ + $v_H[\rho _{0}]$ + $v_x[\rho _{0}]$, whereas for a DFT reference the selected induced kernel is added as in Eq.~\eqref{eq:revB13}. Writing $H^{\rm MF}=H_0+\delta U+K\delta\rho$, where $\delta U=\lambda U\delta(t)$ is the kick of Sec.~\ref{sec:lr_prop}, and linearizing the commutator equation gives
\begin{equation}
i\partial_t\,\delta\rho = [H_0,\,\delta\rho] + [\delta U + K\delta\rho,\,\rho_0].
\label{eq:rev7}
\end{equation}
Its causal solution is

\begin{equation}
\delta\rho(t) = -i\int_{0^-}^{t} dt'\,e^{-iH_0(t-t')}\,[\delta H^{\rm MF}(t'),\,\rho_0]\,e^{iH_0(t-t')},
\label{eq:revC9}
\end{equation}
where $\delta H^{\rm MF} = \delta U$ + $K\delta \rho$ and the lower limit includes the impulse once. The integral defines $L_{0}^R$ $\delta H^{\rm MF}$ and hence yields Eq.~\eqref{eq:BSE_TDHF}, so that $\delta\rho=\lambda L^RU=\lambda R$ to first order, in agreement with Eq.~\eqref{eq:rev6}. Equation~\eqref{eq:rev7} is linear in $\delta U$ and holds for any source, Hermitian or not, and this linearity is what justifies combining the two Hermitian responses in Eqs.~\eqref{eq:rev13} and \eqref{eq:revB11}. For a Hermitian source the density response is Hermitian, because $H^{\rm MF}[\rho ]$ is Hermitian whenever $\rho$ is. For the non-Hermitian Fock source, $\delta \rho = L^R$ $U$ is the complex-linear extension of this map. Since Hermitian operators span all operators over the complex numbers, $L^R$ is fully determined by Hermitian kicks, and $(L^RU)^\dagger=L^RU^\dagger$.

A non-Hermitian source cannot be applied directly as a kick, because kicking the orbitals with $A=e^{-i\lambda U}$ changes the density matrix to $A\rho _{0}A^{\dagger}$, whose first-order change, $-i\lambda (U\rho _{0} - \rho _{0}U^{\dagger})$, is not the response to $U$. That response corresponds instead to $A\rho _{0}A^{-1}$, with first-order change $-i\lambda [U, \rho _{0}]$, which is not Hermitian. It is therefore obtained from the Hermitian decomposition of Eq.~\eqref{eq:rev12}.

Together, Eqs.~\eqref{eq:rev7} and \eqref{eq:revC9} show that the linearized propagation solves Eq.~\eqref{eq:BSE_TDHF} for the chosen reference and kernel. Each term of the iterative expansion of Eq.~\eqref{eq:BSE_TDHF} corresponds to one more cycle in which the induced potential acts back on the density matrix, and the propagation sums these terms without forming the kernel explicitly.

Three conditions qualify the identification of the propagated response with $\mathcal{L}$ in Appendix~\ref{sec:contour_conventions}. First, for a DFT reference only the selected induced terms are updated, so $K$ is the Hartree, Fock, or Hartree--Fock kernel evaluated around a Kohn--Sham $G_{0}$ rather than the derivative of the self-energy that generated $G_{0}$. The response is then the one-shot response of that kernel and is not conserving in the Baym--Kadanoff sense, and the same applies to the static model interaction used for Ni. Second, a stochastic reference built from a finite number $N_{\eta}$ of occupied states is stationary only on average, which is handled by the unperturbed trajectory of Appendix~\ref{sec:stochastic_density_green} and leaves a bias that vanishes as $N_{\eta}$ increases. Third, fixed fractional occupations make $L_{0}^R$ the independent-particle response of an ensemble with occupations $f_n$, which we combine with the zero-temperature branch relation of Appendix~\ref{sec:time_ordering}, treating the smearing as a numerical device.

\clearpage
\section{Molecular ionization energies}
\setcounter{equation}{0}
\label{sec:molecular_table}

Table~\ref{tab:gw_sosex_comparison} lists the molecular ionization energies discussed in Sec.~\ref{sec:ar}.
\begin{table}[htbp]
\centering
\caption{Vertical ionization energies (eV), given by the negative of the quasiparticle energy of the highest occupied molecular orbital (HOMO), from $GW$ and $GW$+SOSEX starting from PBE. The Ar values therefore differ from the Hartree--Fock-reference results of Fig.~\ref{fig:ar_single_bubble_self_energy}. The columns labeled ``Ref.'' are deterministic all-electron results from Ref.~\cite{Ren2015SOSEX}, and the columns prefixed by ``s'' are the present stochastic pseudopotential calculations. The quoted uncertainties estimate the stochastic sampling error. The numerical settings are given in Appendix~\ref{sec:calculation_settings}.}
\label{tab:gw_sosex_comparison}
\begin{tabular}{lcccc}
\hline
& \multicolumn{2}{c}{$GW$} & \multicolumn{2}{c}{$GW$+SOSEX} \\
System & Ref. & s$GW$ & Ref. & s$GW$+SOSEX \\
\hline
Ar  & 15.21 & $15.40 \pm 0.05$ & 15.58 & $15.90 \pm 0.05$ \\
CO  & 13.46 & $13.30 \pm 0.05$ & 14.20 & $13.96 \pm 0.05$ \\
N$_2$ & 14.88 & $14.85 \pm 0.05$ & 15.66 & $15.91 \pm 0.05$ \\
LiF & 9.94  & $9.24 \pm 0.05$  & 11.13 & $10.61 \pm 0.05$ \\
F$_2$ & 15.08 & $15.07 \pm 0.05$ & 16.06 & $16.18 \pm 0.05$ \\
He  & 23.59 & $22.97 \pm 0.05$ & 24.37 & $24.08 \pm 0.05$ \\
\hline
\end{tabular}
\end{table}

\end{appendices}

\setlength{\bibsep}{0.8em}
\bibliography{sn-bibliography_revised}
\end{document}